\pdfoutput=1
\documentclass[11pt,a4paper]{article}
\usepackage[T1]{fontenc}
\usepackage[utf8]{inputenc}
\usepackage{lmodern}
\usepackage{textcomp}
\usepackage{amsmath,amssymb}
\usepackage[margin=25mm]{geometry}
\usepackage{setspace}
\usepackage{graphicx}
\usepackage{float}
\usepackage{needspace}
\usepackage{pdflscape}
\usepackage{longtable,booktabs,array,calc}
\usepackage[font={small,stretch=1.0},labelformat=empty]{caption}
\usepackage{microtype}
\usepackage{xurl}
\usepackage[hidelinks]{hyperref}
\usepackage{newunicodechar}
\providecommand{\tightlist}{\setlength{\itemsep}{0pt}\setlength{\parskip}{0pt}}
\newunicodechar{−}{\ensuremath{-}}
\newunicodechar{×}{\ensuremath{\times}}
\newunicodechar{≈}{\ensuremath{\approx}}
\newunicodechar{≤}{\ensuremath{\le}}
\newunicodechar{≥}{\ensuremath{\ge}}
\newunicodechar{±}{\ensuremath{\pm}}
\newunicodechar{→}{\ensuremath{\rightarrow}}
\newunicodechar{·}{\ensuremath{\cdot}}
\newunicodechar{∈}{\ensuremath{\in}}
\newunicodechar{′}{\ensuremath{'}}
\newunicodechar{∞}{\ensuremath{\infty}}
\newunicodechar{≠}{\ensuremath{\neq}}
\newunicodechar{⌊}{\ensuremath{\lfloor}}
\newunicodechar{⌋}{\ensuremath{\rfloor}}
\newunicodechar{⌈}{\ensuremath{\lceil}}
\newunicodechar{⌉}{\ensuremath{\rceil}}
\newunicodechar{₂}{\ensuremath{_2}}
\newunicodechar{α}{\ensuremath{\alpha}}
\newunicodechar{β}{\ensuremath{\beta}}
\newunicodechar{γ}{\ensuremath{\gamma}}
\newunicodechar{δ}{\ensuremath{\delta}}
\newunicodechar{ε}{\ensuremath{\varepsilon}}
\newunicodechar{ζ}{\ensuremath{\zeta}}
\newunicodechar{η}{\ensuremath{\eta}}
\newunicodechar{θ}{\ensuremath{\theta}}
\newunicodechar{ι}{\ensuremath{\iota}}
\newunicodechar{κ}{\ensuremath{\kappa}}
\newunicodechar{λ}{\ensuremath{\lambda}}
\newunicodechar{μ}{\ensuremath{\mu}}
\newunicodechar{ν}{\ensuremath{\nu}}
\newunicodechar{ξ}{\ensuremath{\xi}}
\newunicodechar{π}{\ensuremath{\pi}}
\newunicodechar{ρ}{\ensuremath{\rho}}
\newunicodechar{σ}{\ensuremath{\sigma}}
\newunicodechar{τ}{\ensuremath{\tau}}
\newunicodechar{υ}{\ensuremath{\upsilon}}
\newunicodechar{φ}{\ensuremath{\varphi}}
\newunicodechar{χ}{\ensuremath{\chi}}
\newunicodechar{ψ}{\ensuremath{\psi}}
\newunicodechar{ω}{\ensuremath{\omega}}
\newunicodechar{Γ}{\ensuremath{\Gamma}}
\newunicodechar{Δ}{\ensuremath{\Delta}}
\newunicodechar{Θ}{\ensuremath{\Theta}}
\newunicodechar{Λ}{\ensuremath{\Lambda}}
\newunicodechar{Ξ}{\ensuremath{\Xi}}
\newunicodechar{Π}{\ensuremath{\Pi}}
\newunicodechar{Σ}{\ensuremath{\Sigma}}
\newunicodechar{Φ}{\ensuremath{\Phi}}
\newunicodechar{Ψ}{\ensuremath{\Psi}}
\newunicodechar{Ω}{\ensuremath{\Omega}}
\newunicodechar{⁻}{\textsuperscript{\textminus}}
\newunicodechar{⁰}{\textsuperscript{0}}
\newunicodechar{¹}{\textsuperscript{1}}
\newunicodechar{²}{\textsuperscript{2}}
\newunicodechar{³}{\textsuperscript{3}}
\newunicodechar{⁴}{\textsuperscript{4}}
\newunicodechar{⁵}{\textsuperscript{5}}
\newunicodechar{⁶}{\textsuperscript{6}}
\newunicodechar{⁷}{\textsuperscript{7}}
\newunicodechar{⁸}{\textsuperscript{8}}
\newunicodechar{⁹}{\textsuperscript{9}}
\newunicodechar{µ}{\textmu}

\begin{document}
\begin{center}
{\Large\bfseries Instance hardness for quantum optimization in breast-cancer screening: a pre-specified benchmark from national operations to cross-view lesion matching\par}
\vspace{1.2em}
{\large Achraf Toufah, Rana Saad and Moulay Youssef El Hafidi$^{*}$\par}
\vspace{0.6em}
{\small Qanary Inc., Dover, Delaware, United States\\
$^{*}$Corresponding author: \href{mailto:myelhafidi@qanary.net}{myelhafidi@qanary.net}\par}
\end{center}
\vspace{0.6em}
{\small\setstretch{1.0}
\noindent\textbf{ORCID:} A. Toufah \mbox{0009-0006-6802-3905}; R. Saad \mbox{0009-0005-5806-2604}; M. Y. El Hafidi \mbox{0000-0001-7413-3293}\par\smallskip
\par}
\begin{abstract}
As a first step in targeting quantum optimization at healthcare operations, we measure under pre-specified rules which instances are hard for state-of-the-art classical solvers at the two scales of breast-cancer screening: national operations and the per-exam pipeline. Of twelve operations candidates, five were benchmarked on synthetic instances calibrated to published Saudi screening statistics and seven assessed analytically. A candidate was classically certified if a solver proved an optimality gap of at most 1.0\% within the operational time limit on every realistic instance. All five were certified. CP-SAT proved optimality at national scale for radiologist rostering, double-reading assignment and matched-cohort selection, and a gap of 0.16\% for screening-site location. Mobile-unit routing shows how far measured hardness depends on the formulation: arc-based models left gaps of 72.7--96.8\%, whereas a route-based model, added after the first results, proved optimality at cluster scale and gaps of at most 0.77\% at national scale. As quadratic unconstrained binary optimization (QUBO) problems, the national instances need 9,388 to 120,000 variables, more than current annealers have qubits. Per exam, a QUBO for cross-view lesion correspondence went beyond a linear assignment in 7 of 200 patient-sides and 7 of 151 held-out sides, classical solvers returned the proven optimum on 637 of 638 instances, and the best classical rule equalled or exceeded the full QUBO in ground-truth overlap. The generators, tested formulations and certified optima are a reference for new classical methods and for device runs, which can start with the smallest single-site and per-exam instances.
\end{abstract}
\clearpage
\hypertarget{introduction}{%
\section{1. Introduction}\label{introduction}}

A screening programme is, operationally, a set of recurring combinatorial problems. A national breast-cancer screening service rosters accredited readers, assigns each exam to two of them, places fixed and mobile imaging units against a demand surface, routes those units, and selects matched cohorts for its own audits. Each of these problems recurs on a fixed cadence, and problems of these classes are regularly proposed for quantum optimization; nurse scheduling, for example, has been run on a quantum annealer (Ikeda et al., 2019). Inside the imaging pipeline sits a second family of candidates: per-exam assignment problems, of which cross-view lesion correspondence, deciding which candidate detections on the craniocaudal (CC) and mediolateral-oblique (MLO) views of one breast are the same lesion, has the most direct precedent in quantum computer vision, where graph matching and permutation synchronization have been posed as quadratic unconstrained binary optimization (QUBO) problems and run on annealers (Birdal et al., 2021; Yurtsever et al., 2022).

Operational research has studied several of these problems for health services, and for screening itself. Verter and Lapierre (2002) located preventive health care facilities, de Campos et al.~(2024) placed mammography units under several objectives in a case study, and de Araujo et al.~(2023) routed mobile mammography units with an evolutionary algorithm. Rostering of hospital staff has a long literature (Burke et al., 2004), and integrated hospital timetabling was the subject of a recent competition (Ceschia et al., 2025). Studies of this kind look for good plans. We ask a question that comes before any new optimizer, classical or quantum: at the size of a national programme, which of these problems still leave room for a better one?

Instance size and instance hardness are the two quantities that decide where quantum optimization can contribute. The proposed framework for quantum advantage of Lanes et al.~(2025), hereafter the IBM/Pasqal framework, asks that a claimed separation be stated relative to the best known classical method, and for optimization it identifies individual problem classes and specific problem instances as the most promising targets (Lanes et al., 2025, Section III). Measuring instance hardness is therefore the first step of any quantum-optimization programme in healthcare.

This paper takes that step at both scales of a screening service, with the decision rule fixed in advance. Three design choices follow from the framework.

\begin{enumerate}
\def\labelenumi{\arabic{enumi}.}
\tightlist
\item
  \textbf{The endpoint is a certificate.} For an optimization problem whose objective is a deterministic function of the solution, the framework's validation route for scorable problems applies directly: the solution with the smallest cost is the best answer (Lanes et al., 2025, Section II.A.3). A solver that returns a proven optimality gap of zero has shown that no better solution exists, a stronger statement than any statistical comparison, which is why three seeds per cell suffice for this endpoint on the generated instances.
\item
  \textbf{Certified classical baselines are part of the contribution.} A certified classical optimum is the reference that any quantum method must meet, and the framework describes this interplay between classical and quantum methods as driving progress in both (Lanes et al., 2025, Section II.B).
\item
  \textbf{Readiness is the deliverable.} Writing each problem as a QUBO, from which the Ising form follows by a change of variables, testing that form against proven optima, comparing each instance's size with annealer ceilings, and releasing a seeded generator with a sourced parameter sheet means the benchmark can be re-run in days whenever hardware or algorithms change. The formulations, the instances and the acceptance criterion are therefore in place before that comparison is made.
\end{enumerate}

All annealing arms were run on classical hardware: simulated annealing and simulated quantum annealing, a path-integral Monte Carlo simulation of quantum annealing dynamics, on CPU. No quantum hardware was used.

\hypertarget{contributions}{%
\subsection{1.1 Contributions}\label{contributions}}

\begin{itemize}
\tightlist
\item
  A pre-specified benchmark of twelve screening-operations candidates under a classical-certification rule fixed in the generator's source code, with a seeded instance generator for five of them calibrated to published Saudi screening statistics. All five are certified at national scale.
\item
  A measured example of how far instance hardness depends on the formulation: on the same routing instances, arc-based models leave gaps of 72.7--96.8\% and a route-based model proves gaps of at most 0.77\%, with certificates that can be checked without a solver.
\item
  QUBO forms of the five benchmarked problems, tested against proven optima on small instances, with size-to-ceiling factors between each national instance and the largest clique that two annealer graphs can hold.
\item
  A pre-specified evaluation of per-exam cross-view lesion correspondence as a QUBO on a main and a held-out cohort: candidate structure classified before solving, optima certified by enumeration or CP-SAT, three classical CPU solvers and five classical matching rules compared with the certified optimum and with ground truth, and confidence re-ranking evaluated with study-level bootstrap intervals and minimum detectable effects; it identifies detector confidence and assignment rules as the baseline a quadratic matching term must exceed.
\end{itemize}

\hypertarget{methods}{%
\section{2. Methods}\label{methods}}

\hypertarget{arm-a-screening-operations-benchmark}{%
\subsection{2.1 Arm A: screening-operations benchmark}\label{arm-a-screening-operations-benchmark}}

\textbf{Candidate enumeration.} Twelve candidates were enumerated on a single criterion: the instance size is set by operations, networks or design spaces rather than by biology. Five were benchmarked computationally and seven were assessed analytically, with the reason stated per candidate (Table A1).

\textbf{Classical-certification rule, fixed before any run.} The rule, written into the generator's source code before the first run, classified a candidate as classically certified if, on every realistic-scale instance (single site, cluster and national; three seeds each), a tuned classical solver returned a solution with a proven optimality gap of at most 1.0\% within the per-scale time limit. Instances beyond realistic national scale were reported separately and did not enter the rule. Time limits were 60 s at single-site and cluster scale and 300 s at national and beyond-national scale, reflecting the cadence at which each problem is solved in practice: daily for reading assignment, monthly for rostering and routing, and once for facility location and cohort design.

\textbf{Instance generation.} Instances are generated from seeded numpy random streams with per-candidate seed offsets, so every instance is exactly reproducible. Scale parameters come from a parameter sheet that cites one published source per row: a national annual screening target of about 200,000 mammograms; roughly 20 health clusters; 5,150 registered radiologists, of whom 69 are breast-imaging or women's-imaging subspecialists; 1,818 Ministry of Health radiologists as the generalist pool; and 300--600 candidate mobile-unit stops. The five benchmarked formulations are a constraint model for radiologist shift rostering, a p-median mixed-integer programme for screening-site and mobile-unit location, a generalized assignment model for double reading, a matching mixed-integer programme for multi-site matched-cohort selection, and a vehicle-routing model over the unit-days of a week, built on CP-SAT circuit constraints, for mobile-unit routing. All five are written out in the Supplementary material (Note S1).

\textbf{Classical arm.} OR-Tools CP-SAT 9.15.6755 (Perron and Furnon, 2026) with 8 workers on 8 cores and three seeds per cell, in one configuration per cell: the solver's default portfolio with the worker count set to the core count and no per-instance parameter search. A complete reproduction run of the unchanged generator with the same solver version reproduced the instance size of every cell; cells whose status changed are listed in the released comparison file.

\textbf{Routing baselines.} Because CP-SAT is not the field-standard vehicle-routing solver, two further arms were run on the same routing instances under a protocol addendum fixed before any baseline run: the OR-Tools routing solver with a path-cheapest-arc start and guided local search (R1), and LKH-3.0.10 (Helsgaun, 2000, 2017) on the same instance written as a capacitated vehicle-routing problem (R2), each in one configuration fixed in advance and under the same time limits. Every R1 and R2 solution was checked independently for coverage, capacity and forbidden arcs. The CP-SAT routing model of the generator represents each unit-day as a circuit in which the depot may be skipped, which makes it a depot-free relaxation of the stated problem: its bound is valid but weaker, and its objective is not a feasible route plan. A depot-corrected CP-SAT model, identical except that a unit-day visiting any stop must visit the depot, was run as a further arm. Both CP-SAT models describe a route by its arcs, and we call them arc-based. The gap reported for them is the best feasible objective (R1, R2 or depot-corrected CP-SAT) against the best valid lower bound at the registered time limit, the larger of the two CP-SAT bounds; this reading is a declared protocol deviation, and every other reading computed gives the same outcome (Section 3.8). One-hour CP-SAT runs on the cluster cells measured how far the bound tightens with more time.

\textbf{Route-based routing model.} A further arm, R3, describes the same problem by whole routes. Each stop is visited once in the weekly plan, unit-days are interchangeable, and a unit-day has at most three stops (single site and cluster) or four (national). The stated problem is therefore a capacitated vehicle-routing problem with a limited number of short routes, for which the standard exact approach is a set-partitioning model with one binary variable per feasible route (Balinski and Quandt, 1964; Costa et al., 2019). R3 solves the linear relaxation of this model by column generation, with HiGHS 1.16.1 (Huangfu and Hall, 2018) for the linear programmes and an exact search over all feasible routes in every round. Because all distances are integers, the value of the relaxation is rounded up to give the lower bound. The integer programme over the generated routes gives a plan. Where at most one million routes can belong to a plan better than the best one known, all of them are listed, and the integer programme over this complete list proves optimality.

R3 was added on 26 December 2026, after the results of the other arms were known. Its method, its acceptance test (the three proven single-site optima) and the consequence of each possible outcome were written down before it was run on any cluster or national instance. It ran in one configuration, within the registered time limits, on a virtual machine with four cores. Its results were then checked without its solver. The dual prices of each relaxation were compared with the length of every feasible route in every order, up to 644 million ordered routes per instance, which proves the bound by weak duality. The single-site and cluster optima were reproduced by a second solver (SCIP, as shipped with OR-Tools 9.10) on a separately generated list of all routes. Every plan passed the same check for coverage, capacity and forbidden arcs as those of R1 and R2 (Note S4).

\textbf{Cells beyond national scale.} The rule does not cover these cells, and CP-SAT left two problems there without a proof within 1\%. After the routing result, each of the two was given the standard method of its problem class, once and in one configuration: R3 for routing, and for site location a Lagrangian relaxation of the assignment constraints with a swap search (Note S5). A separate program evaluated every bound and plan again.

\textbf{Quantum arm.} The quantum arm at this scale is the QUBO form of each problem together with its size-to-ceiling factor. Constraints enter as squared or pairwise penalties, with binary slack variables where an inequality needs them (Lucas, 2014; Glover et al., 2022); routing is written with one variable per stop, unit-day and position, which needs no slack. The forms, their penalty weights and their tests are in the Supplementary material (Notes S2 and S3): on small instances of every problem, the minimum of the QUBO was equal to the optimum of the model. The size-to-ceiling factor is the number of QUBO variables of a national instance divided by the largest fully connected problem (clique) that an annealer graph can hold. We computed these reference ceilings with the clique embedder of minorminer 0.2.23 (D-Wave Systems, 2026) on the graphs of the two current processor families, without missing qubits: 180 variables on Pegasus P16, which has 5,640 qubits (Boothby et al., 2020), and 184 on Zephyr Z12, which has 4,800 (D-Wave Quantum Inc., 2025). A deployed processor lacks some qubits, which lowers the ceiling; about 100 has been reported for one Advantage2 processor (Jeong et al., 2026). A clique is the reference for dense interaction graphs; the device-level embedding of each form, which depends on its sparsity, is the next measurement (Section 4.7). No annealer was used.

\hypertarget{arm-b-per-exam-cross-view-lesion-correspondence}{%
\subsection{2.2 Arm B: per-exam cross-view lesion correspondence}\label{arm-b-per-exam-cross-view-lesion-correspondence}}

\textbf{Formulation.} For one patient-side, the binary variable \(x_{ij}\) equals 1 if CC candidate i and MLO candidate j are the same lesion. The objective is

\begin{equation*}
Q(x)=\sum_{ij}\tilde d_{ij}\,x_{ij}+A\sum_{i}\sum_{j<k}x_{ij}x_{ik}+A\sum_{j}\sum_{i<k}x_{ij}x_{kj}+\gamma\sum_{i<k}\sum_{j\neq l}g_{ijkl}\,x_{ij}x_{kl}
\end{equation*}

with \(\tilde d_{ij}=d_{ij}-\tau\) a threshold-centred unary cost, A a one-to-one penalty applied symmetrically in both views, and \(\gamma\,g_{ijkl}\) a nipple-distance consistency penalty between pairs of selected matches. The unary cost \(d_{ij}\) combines four cues at fixed weights: geometry 0.35 (distance between the candidates' projected positions), size 0.20, appearance 0.30 (distance between detector embeddings) and detector confidence 0.15 (difference between the two views). Each cue is scaled to {[}0, 1{]} by its 1st and 99th percentiles over the candidate pairs of the run and setting. The threshold is \(\tau\) = 0.45, the penalty A = 2 and the consistency weight \(\gamma\) = 0.5. The one-to-one penalties are quadratic but only encode the assignment constraints; the \(\gamma\) term is the only interaction beyond them, and it can be active only when at least two candidates exist in both views. Candidates may remain unmatched.

\textbf{Candidate structure, classified before solving.} Each patient-side was labelled missing candidates (no candidate in at least one view), trivial one-to-one (one candidate in each view), linear assignment (candidates in both views, but only one in one of them) or multi-candidate quadratic (at least two in each view), and, as pre-declared, results are reported separately for the quadratic slice.

\textbf{Exact optima.} Every instance with candidates in both views was solved exactly: by enumerating all one-to-one partial matchings up to 24 variables, cross-checked by full enumeration of all assignments up to 20 variables, and above 24 variables by CP-SAT (Perron and Furnon, 2026) with a proof of optimality. The certified optimum is the reference for every solver and rule.

\textbf{Solvers.} Simulated annealing in two implementations (dimod and neal, from the D-Wave Ocean software; D-Wave Systems, 2026) and OpenJij simulated quantum annealing (OpenJij, 2026), a path-integral Monte Carlo method, each received the identical QUBO, 500 reads of 1,000 sweeps and seed 42; timing covered the solver call only. A solver recovers the optimum when its best read attains the certified energy. Cost is reported as time per read \(t_{\mathrm{read}}\) and as time to solution at 99\% success, TTS99 = \(t_{\mathrm{read}}\cdot\ln(0.01)\) / ln(1 − s), where s is the fraction of reads at the optimum (TTS99 = \(t_{\mathrm{read}}\) when s = 1).

\textbf{Classical matching rules.} Five rules use the same unary costs: the single pair with the highest mean detector confidence; the single pair with the lowest unary cost; the single pair with the lowest geometry cost; greedy assignment, which accepts pairs in increasing unary cost while \(\tilde d<0\); and Hungarian assignment (Kuhn, 1955), which completes an assignment on d and then drops the pairs with \(\tilde d\ge 0\). The exact optimum of the QUBO with \(\gamma\) = 0, the best partial matching on the unary costs, is a further reference; it can differ from the Hungarian rule, because dropping pairs after a complete assignment can leave a better partial matching unused.

\textbf{Ground truth.} A selected pair overlaps ground truth when its CC and MLO candidates each reach an intersection over union of at least 0.10 with an annotated mass box in their view. The matching endpoint is the share of selected pairs that overlap ground truth in both views, with Clopper--Pearson 95\% intervals (Clopper and Pearson, 1934); paired comparisons on the quadratic sides use the exact McNemar test (McNemar, 1947).

\textbf{Term ablation and sensitivity.} Each unary cue and the consistency term were removed in turn, and A ∈ \{1, 2, 4\}, \(\gamma\) ∈ \{0, 0.25, 0.5, 1\} and \(\tau\) ∈ \{0.35, 0.45, 0.55\} were varied one at a time; the outcome is the share of sides with candidates in both views whose selected match changes.

\textbf{Confidence re-ranking.} Four variants re-score each candidate: detector confidence alone (V0); a fixed boost \(\delta\) for candidates in a selected pair (V1); the boost weighted by the fraction of simulated-quantum-annealing reads that select the pair (V2); and a two-sided gate that adds \(\delta\) to matched candidates and subtracts \(\delta\)′ from unmatched ones (V3). The pre-specified values are \(\delta\) = \(\delta\)′ = 0.05; tuned values were chosen on the main cohort from \{0.02, 0.04, \ldots, 0.10\} and applied once to the held-out cohort. The primary endpoint is the area under the precision--recall curve (AUPRC); sensitivity is read at 0.5, 1, 2 and 4 false positives per image (FPPI). A candidate is a true positive when it reaches an intersection over union of at least 0.10 with a mass box not already claimed by a higher-scoring candidate. Intervals come from 2,000 bootstrap resamples of studies (Efron and Tibshirani, 1993); the three differences from V0 are Holm-adjusted (Holm, 1979), and the minimum detectable effect (MDE) is 2.80 times the bootstrap standard deviation of the difference (two-sided \(\alpha\) = 0.05, power 0.80). Four keep-or-drop checks were fixed before the first operating-point evaluation: (1) the held-out operating point moves, that is, a sensitivity at a listed FPPI changes or an AUPRC difference interval excludes zero; (2) the signal beats the fixed matched-pair boost (V2 or V3 against V1, paired interval excluding zero); (3) the two-sided gate, which also demotes single-view candidates, beats the boost alone (V3 against V1); and (4) the quantum-annealing framing is dropped unless checks 1--3 hold.

\textbf{Data, detector and acceptance.} Patient-sides are from VinDr-Mammo (Nguyen et al., 2023; Pham et al., 2022), a public full-field digital mammography dataset distributed on PhysioNet under restricted access (registration and a signed data use agreement), with its mass annotations as ground truth. The detector is a YOLO11s model (Jocher and Qiu, 2024) fine-tuned for masses from generic pretrained weights at 960 px for 60 epochs. Two cohorts were analysed: the 200 patient-sides of the original analysis (main cohort), and a held-out cohort of all 105 official test-split studies with a mass image (210 sides), none of which appears in the detector's training or validation manifests; both views are available for evaluation on 151 of the 210 held-out sides. Inference at 1024 px, the size of the original analysis, is primary, and 960 px, the training size, is a sensitivity analysis. The default setting keeps candidates with confidence of at least 0.10, at most 8 per view; a permissive setting (0.03, at most 20) is a diagnostic. One released script ran every analysis on the exported candidates; before any analysis, six pre-specified acceptance checks confirmed that the exports reproduce the structure counts and matching results recorded in the original analyses, and all six passed.

\hypertarget{protocol-and-deviations}{%
\subsection{2.3 Protocol and deviations}\label{protocol-and-deviations}}

Decision rules were fixed before the runs they govern: the classical-certification rule in the generator's source code for Arm A; for Arm B, the reporting rule for the quadratic slice, a falsification rule (if greedy or Hungarian matching already reaches the exact optimum on essentially all realistic instances, the problem is not hard enough at this scale) and the four keep-or-drop checks, followed by an analysis plan for the evaluation reported here, written before the candidates were exported and approved before the analysis was run. The protocol record, released with the code, states which elements were fixed in advance and lists every deviation with its reason, among them global rather than per-instance cost normalization in Arm B, an Arm B endpoint revised after an interim result, the routing reading and the route-based routing model described above, the reproduction run of Arm A, the QUBO forms written out and tested after the benchmark, and the addition of the held-out Arm B cohort.

\hypertarget{use-of-a-language-model}{%
\subsection{2.4 Use of a language model}\label{use-of-a-language-model}}

Claude (Anthropic) was used under the authors' supervision to write and check the evaluation script of Arm B with its tests, the route-based routing model, the location method for the cells beyond national scale and the checks of both, the programs for the QUBO forms and the annealer graphs, and the figure scripts, and to check reference records and quoted numbers. The authors reviewed the output. The use of the tool in writing is declared at the end of the article.

\hypertarget{results}{%
\section{3. Results}\label{results}}

\hypertarget{candidates-and-outcomes}{%
\subsection{3.1 Candidates and outcomes}\label{candidates-and-outcomes}}

Twelve candidates were enumerated. All five benchmarked candidates were classically certified at every realistic scale, four by CP-SAT and mobile-unit routing by the route-based model (Section 3.8); the seven analytical assessments found the remaining candidates classically tractable, for the reasons stated in Table A1.

Candidates 9, 10 and 12 have at most 200 variables, about the size of the reference clique ceilings, and are solved directly by classical methods (Table A1). Table 2 gives each national instance's size against the reference ceilings.

\hypertarget{certified-optima-at-national-scale}{%
\subsection{3.2 Certified optima at national scale}\label{certified-optima-at-national-scale}}

Table 1 lists, for every candidate and scale, the time needed to prove optimality.

\needspace{14\baselineskip}

\textbf{Table 1. Wall-clock time to proven global optimality, by candidate and scale (three seeds per cell).} The solver is CP-SAT, except for the route-based model of mobile-unit routing, R3. n optimal counts seeds that reached proven optimality; worst gap is the largest residual proven gap across the seeds of the cell and, for routing, is measured from the best known plan to the best bound of the models named (Table 7). The binary variables of the route-based model are the routes generated. Double-reading assignment beyond national scale was run on one seed.

{\scriptsize\setstretch{1.0}\setlength{\tabcolsep}{2.6pt}\begin{longtable}[]{@{}
  >{\raggedright\arraybackslash\hspace{0pt}}p{(\columnwidth - 14\tabcolsep) * \real{0.2832}}
  >{\raggedright\arraybackslash\hspace{0pt}}p{(\columnwidth - 14\tabcolsep) * \real{0.1040}}
  >{\raggedright\arraybackslash\hspace{0pt}}p{(\columnwidth - 14\tabcolsep) * \real{0.1689}}
  >{\raggedright\arraybackslash\hspace{0pt}}p{(\columnwidth - 14\tabcolsep) * \real{0.0711}}
  >{\raggedright\arraybackslash\hspace{0pt}}p{(\columnwidth - 14\tabcolsep) * \real{0.0937}}
  >{\raggedright\arraybackslash\hspace{0pt}}p{(\columnwidth - 14\tabcolsep) * \real{0.0937}}
  >{\raggedright\arraybackslash\hspace{0pt}}p{(\columnwidth - 14\tabcolsep) * \real{0.1143}}
  >{\raggedright\arraybackslash\hspace{0pt}}p{(\columnwidth - 14\tabcolsep) * \real{0.0711}}@{}}
\toprule\noalign{}
\begin{minipage}[b]{\linewidth}\raggedright\hspace{0pt}
Candidate
\end{minipage} & \begin{minipage}[b]{\linewidth}\raggedright\hspace{0pt}
Scale
\end{minipage} & \begin{minipage}[b]{\linewidth}\raggedright\hspace{0pt}
Binary vars
\end{minipage} & \begin{minipage}[b]{\linewidth}\raggedright\hspace{0pt}
Seeds
\end{minipage} & \begin{minipage}[b]{\linewidth}\raggedright\hspace{0pt}
n optimal
\end{minipage} & \begin{minipage}[b]{\linewidth}\raggedright\hspace{0pt}
Worst gap (\%)
\end{minipage} & \begin{minipage}[b]{\linewidth}\raggedright\hspace{0pt}
Time to optimal (s), min--max
\end{minipage} & \begin{minipage}[b]{\linewidth}\raggedright\hspace{0pt}
Time limit (s)
\end{minipage} \\
\midrule\noalign{}
\endhead
\bottomrule\noalign{}
\endlastfoot
Radiologist rostering & single & 448 & 3 & 3 & 0.0 & 0.02--0.03 & 60 \\
Radiologist rostering & cluster & 2,240 & 3 & 3 & 0.0 & 0.10--0.14 & 60 \\
Radiologist rostering & \textbf{national} & \textbf{3,864} & 3 & \textbf{3} & \textbf{0.0} & \textbf{0.28--0.41} & 300 \\
Radiologist rostering & beyond & 16,800 & 3 & 3 & 0.0 & 7.14--10.17 & 300 \\
Screening-site location & single & 5,055 & 3 & 3 & 0.0 & 0.22--0.60 & 60 \\
Screening-site location & cluster & 20,200 & 3 & 3 & 0.0 & 2.85--4.64 & 60 \\
Screening-site location & \textbf{national} & \textbf{75,600} & 3 & \textbf{2} & \textbf{0.1622} & \textbf{52.03--175.0} & 300 \\
Screening-site location & beyond & 201,500 & 3 & 0 & 6.5717 & --- & 300 \\
Double-reading assignment & single & 120 & 3 & 3 & 0.0 & 0.01--0.01 & 60 \\
Double-reading assignment & cluster & 3,000 & 3 & 3 & 0.0 & 0.22--0.27 & 60 \\
Double-reading assignment & \textbf{national} & \textbf{55,200} & 3 & \textbf{3} & \textbf{0.0} & \textbf{3.38--4.73} & 300 \\
Double-reading assignment & beyond & 800,000 & 1 & 0 & 96.3696 & --- & 300 \\
Matched-cohort selection & single & 2,580--2,691 & 3 & 3 & 0.0 & 0.13--0.14 & 60 \\
Matched-cohort selection & cluster & 11,928--12,060 & 3 & 3 & 0.0 & 1.27--1.56 & 60 \\
Matched-cohort selection & \textbf{national} & \textbf{29,856--30,168} & 3 & \textbf{3} & \textbf{0.0} & \textbf{2.72--2.76} & 300 \\
Mobile-unit routing, arc-based models & single & 425--495 & 3 & 3 & 0.0 & 0.97--10.26 & 60 \\
Mobile-unit routing, arc-based models & cluster & 38,225--43,725 & 3 & 0 & 76.6 & --- & 60 \\
Mobile-unit routing, arc-based models & \textbf{national} & \textbf{3,357,500--3,758,500} & 3 & \textbf{0} & \textbf{96.8} & --- & 300 \\
Mobile-unit routing, route-based model & single & 74--105 & 3 & 3 & 0.0 & at most 0.1 & 60 \\
Mobile-unit routing, route-based model & cluster & 3,375--3,841 & 3 & 3 & 0.0 & 0.4--0.6 & 60 \\
Mobile-unit routing, route-based model & \textbf{national} & \textbf{19,431--23,406} & 3 & \textbf{0} & \textbf{0.77} & --- & 300 \\
\end{longtable}}

Screening-site location at national scale closed on two seeds (52.03 s and 175.0 s), and the third stopped at the 300 s limit with a proven gap of 0.1622\%, inside the 1.0\% threshold of the rule; in the reproduction run of the unchanged generator the same seed closed to proven optimality in 287.5 s. The reproduction run also extended mobile-unit routing to national scale (3,357,500--3,758,500 binary variables). The optimum of every matched-cohort instance is zero, because enough controls of the same age exist.

Beyond national scale, outside the rule, CP-SAT closed rostering (Table 1) and, in the reproduction run, matched cohorts on all three seeds (20.8--22.7 s) and double reading on two (93 s and 281 s, with a gap of 0.33\% on the third). It left gaps of 4.9--6.6\% for site location across the two runs and returned no plan for routing. The standard methods of the two problem classes close most of what remained: site location comes to within 0.17--0.25\% of a proven bound in less than 8 s per instance, and routing with 600 stops and 40 units to within 0.40--0.66\% at the 300 s limit (Note S5, Table S3).

Rostering, a problem class with a long literature on its difficulty (Burke et al., 2004), closes in 7.14--10.17 s at 16,800 binary variables, about four times national scale. Figure 1 shows time against model size for all five candidates. The solver does not only find a good solution; it proves that no better one exists, so the certified optima are exact reference values against which any future solver, classical or quantum, can be validated.

\begin{figure}[htb]
\centering
\includegraphics[width=\linewidth,height=0.58\textheight,keepaspectratio]{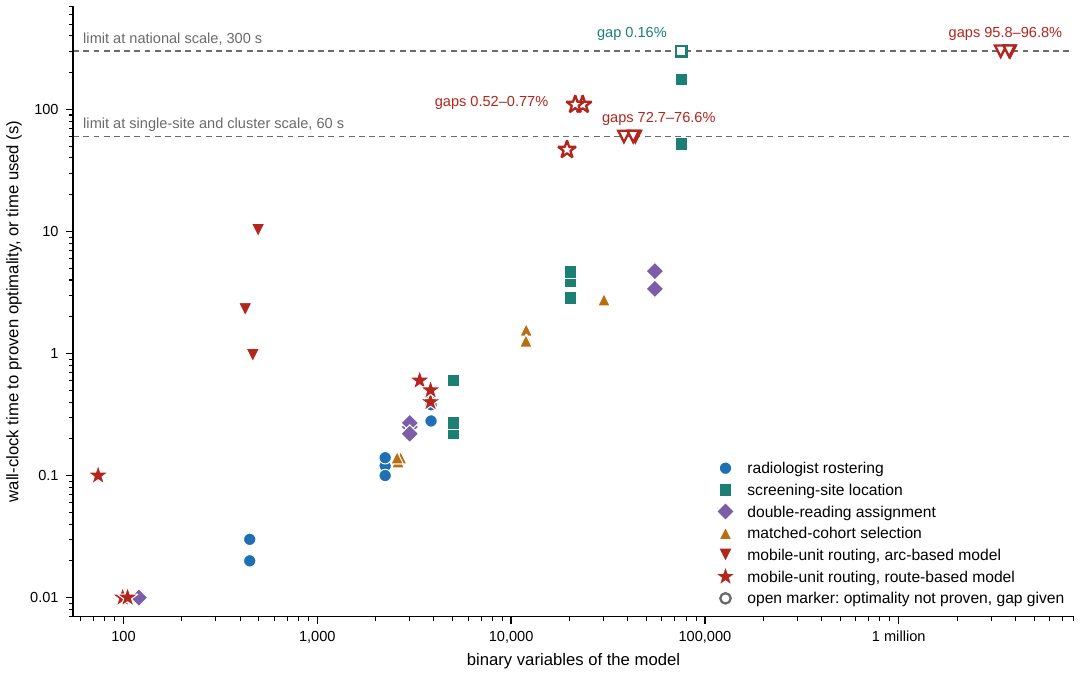}
\caption*{\textbf{Figure 1.} Wall-clock time to proven optimality against the number of binary variables of the model, for the five benchmarked candidates at single-site, cluster and national scale (three seeds per cell). Filled markers reached proven optimality. Open markers did not, and are drawn at the time used with their proven gap. Mobile-unit routing is shown twice: with the depot-corrected arc-based CP-SAT model, where the gap is that of the best known plan against the best arc-based bound, and with the route-based model R3, whose variables are the routes generated. Times below 0.01 s are drawn at 0.01 s.}
\end{figure}

\hypertarget{instance-size-against-annealer-clique-ceilings}{%
\subsection{3.3 Instance size against annealer clique ceilings}\label{instance-size-against-annealer-clique-ceilings}}

Table 2 compares the national instances, in QUBO form, with the reference clique ceilings of two annealer graphs.

\needspace{17\baselineskip}

\textbf{Table 2. Size-to-ceiling factors of the national instances.} QUBO variables include slack variables (Table S1). Factors are QUBO variables divided by the reference ceilings of 180 (Pegasus P16) and 184 (Zephyr Z12), computed on graphs without missing qubits.

{\footnotesize\setstretch{1.0}\setlength{\tabcolsep}{3.5pt}\begin{longtable}[]{@{}
  >{\raggedright\arraybackslash\hspace{0pt}}p{(\columnwidth - 8\tabcolsep) * \real{0.2190}}
  >{\raggedright\arraybackslash\hspace{0pt}}p{(\columnwidth - 8\tabcolsep) * \real{0.3687}}
  >{\raggedright\arraybackslash\hspace{0pt}}p{(\columnwidth - 8\tabcolsep) * \real{0.1441}}
  >{\raggedright\arraybackslash\hspace{0pt}}p{(\columnwidth - 8\tabcolsep) * \real{0.1374}}
  >{\raggedright\arraybackslash\hspace{0pt}}p{(\columnwidth - 8\tabcolsep) * \real{0.1307}}@{}}
\toprule\noalign{}
\begin{minipage}[b]{\linewidth}\raggedright\hspace{0pt}
Candidate
\end{minipage} & \begin{minipage}[b]{\linewidth}\raggedright\hspace{0pt}
Binary variables of the benchmark model
\end{minipage} & \begin{minipage}[b]{\linewidth}\raggedright\hspace{0pt}
QUBO variables
\end{minipage} & \begin{minipage}[b]{\linewidth}\raggedright\hspace{0pt}
Factor vs 180 (Pegasus P16)
\end{minipage} & \begin{minipage}[b]{\linewidth}\raggedright\hspace{0pt}
Factor vs 184 (Zephyr Z12)
\end{minipage} \\*
\midrule\noalign{}
\endhead
\bottomrule\noalign{}
\endlastfoot
Radiologist rostering & 3,864 & 9,388--9,393 & 52.2x & 51.0x \\*
Screening-site location & 75,600 & 75,600 & 420.0x & 410.9x \\*
Double-reading assignment & 55,200 & 55,760 & 309.8x & 303.0x \\*
Matched-cohort selection & 29,856--30,168 & 29,956--30,268 & 166.4x--168.2x & 162.8x--164.5x \\*
Mobile-unit routing & 3,357,500--3,758,500 (arc-based); 19,431--23,406 (routes generated) & 120,000 & 666.7x & 652.2x \\*
\end{longtable}}

The smallest national QUBO, rostering, is 52 times the reference ceiling of Pegasus P16, and all five have more variables than either graph has qubits (5,640 and 4,800). Each QUBO variable needs at least one qubit, so no national instance fits a current annealer as a whole, however sparse it is. Decomposition or a hybrid method is needed at this size, and the certified optima are the reference against which both can be evaluated. Size, like hardness, also depends on the formulation: national routing has 3.36--3.76 million binary variables in the arc-based model and 120,000 in the position-based QUBO.

Single-site instances are the entry point for device runs. Double reading at this scale has 152 QUBO variables and routing has 180. Both lie within the reference ceilings of the two graphs, so an embedding exists on a graph without missing qubits, and their optima are proven. On a deployed processor the device-level embedding is still to be measured (Section 4.7).

\hypertarget{per-exam-structure-where-the-quadratic-term-is-active}{%
\subsection{3.4 Per-exam structure: where the quadratic term is active}\label{per-exam-structure-where-the-quadratic-term-is-active}}

Figure 2 summarizes the per-exam pipeline, and Table 3 classifies every patient-side by candidate structure before solving. At 1024 px in the default setting, the quadratic term was active on 7 of 200 main-cohort sides (3.5\%) and on 7 of 151 held-out sides (4.6\%, 95\% CI 1.9--9.3\%), 6 of them among the 65 held-out sides with a mass annotated in both views. At 960 px the quadratic slice held 4 and 6 sides; the permissive setting enlarged it to 58 and 34 sides at 1024 px. Of the 100 studies of the main cohort, 58 are in the detector's training split and 9 in its validation split; the structure of the 116 sides of the training studies did not differ detectably from that of the held-out sides (Fisher's exact test by class, unadjusted p from 0.077 to 0.86).

\begin{figure}[htb]
\centering
\includegraphics[width=\linewidth,height=0.58\textheight,keepaspectratio]{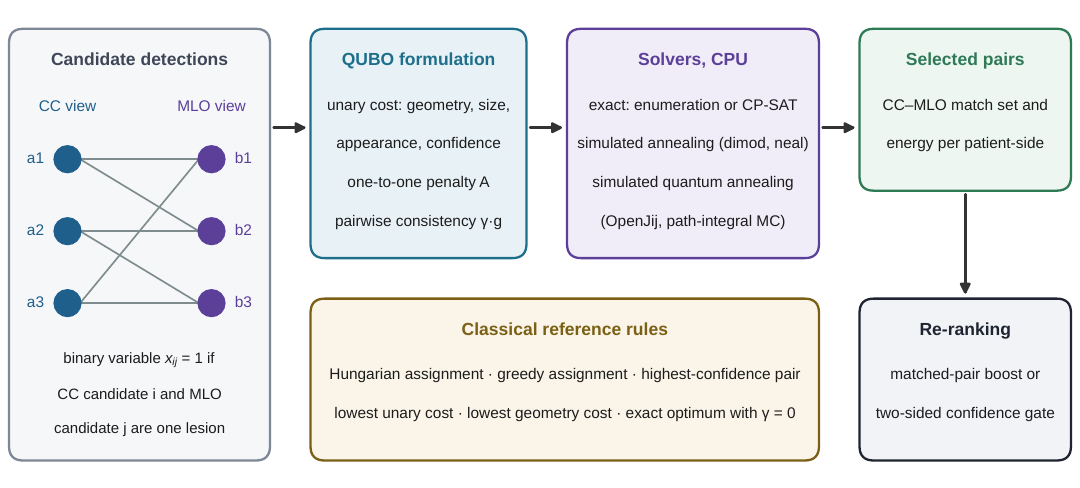}
\caption*{\textbf{Figure 2.} Per-exam cross-view lesion correspondence. Candidate detections in the CC and MLO views of one breast define binary match variables; the QUBO combines a threshold-centred unary cost, a one-to-one penalty and a pairwise nipple-distance consistency term. Each instance is solved exactly (enumeration, or CP-SAT above 24 variables) and by three classical CPU solvers; the selected pairs are compared with five classical matching rules and with the exact optimum at \(\gamma\) = 0, and are used for confidence re-ranking.}
\end{figure}

\needspace{15\baselineskip}

\textbf{Table 3. Candidate structure of the per-exam problem.} Default setting: confidence at least 0.10, at most 8 candidates per view; permissive: 0.03, at most 20. Held-out sides are the 151 of 210 with both views available.

{\scriptsize\setstretch{1.0}\setlength{\tabcolsep}{2.6pt}\begin{longtable}[]{@{}
  >{\raggedright\arraybackslash\hspace{0pt}}p{(\columnwidth - 14\tabcolsep) * \real{0.1080}}
  >{\raggedright\arraybackslash\hspace{0pt}}p{(\columnwidth - 14\tabcolsep) * \real{0.1224}}
  >{\raggedright\arraybackslash\hspace{0pt}}p{(\columnwidth - 14\tabcolsep) * \real{0.1337}}
  >{\raggedright\arraybackslash\hspace{0pt}}p{(\columnwidth - 14\tabcolsep) * \real{0.0988}}
  >{\raggedright\arraybackslash\hspace{0pt}}p{(\columnwidth - 14\tabcolsep) * \real{0.1420}}
  >{\raggedright\arraybackslash\hspace{0pt}}p{(\columnwidth - 14\tabcolsep) * \real{0.1307}}
  >{\raggedright\arraybackslash\hspace{0pt}}p{(\columnwidth - 14\tabcolsep) * \real{0.1337}}
  >{\raggedright\arraybackslash\hspace{0pt}}p{(\columnwidth - 14\tabcolsep) * \real{0.1307}}@{}}
\toprule\noalign{}
\begin{minipage}[b]{\linewidth}\raggedright\hspace{0pt}
Cohort
\end{minipage} & \begin{minipage}[b]{\linewidth}\raggedright\hspace{0pt}
Inference size
\end{minipage} & \begin{minipage}[b]{\linewidth}\raggedright\hspace{0pt}
Setting
\end{minipage} & \begin{minipage}[b]{\linewidth}\raggedright\hspace{0pt}
Patient-sides
\end{minipage} & \begin{minipage}[b]{\linewidth}\raggedright\hspace{0pt}
Missing candidates
\end{minipage} & \begin{minipage}[b]{\linewidth}\raggedright\hspace{0pt}
Trivial one-to-one
\end{minipage} & \begin{minipage}[b]{\linewidth}\raggedright\hspace{0pt}
Linear assignment
\end{minipage} & \begin{minipage}[b]{\linewidth}\raggedright\hspace{0pt}
Multi-candidate quadratic
\end{minipage} \\*
\midrule\noalign{}
\endhead
\bottomrule\noalign{}
\endlastfoot
Main & 1024 px & default & 200 & 127 (63.5\%) & 34 (17.0\%) & 32 (16.0\%) & \textbf{7 (3.5\%)} \\*
Held-out & 1024 px & default & 151 & 104 (68.9\%) & 19 (12.6\%) & 21 (13.9\%) & \textbf{7 (4.6\%)} \\*
Main & 960 px & default & 200 & 132 (66.0\%) & 36 (18.0\%) & 28 (14.0\%) & \textbf{4 (2.0\%)} \\*
Held-out & 960 px & default & 151 & 106 (70.2\%) & 28 (18.5\%) & 11 (7.3\%) & \textbf{6 (4.0\%)} \\*
Main & 1024 px & permissive & 200 & 70 (35.0\%) & 16 (8.0\%) & 56 (28.0\%) & \textbf{58 (29.0\%)} \\*
Held-out & 1024 px & permissive & 151 & 64 (42.4\%) & 12 (7.9\%) & 41 (27.2\%) & \textbf{34 (22.5\%)} \\*
Main & 960 px & permissive & 200 & 85 (42.5\%) & 22 (11.0\%) & 54 (27.0\%) & \textbf{39 (19.5\%)} \\*
Held-out & 960 px & permissive & 151 & 78 (51.7\%) & 17 (11.3\%) & 26 (17.2\%) & \textbf{30 (19.9\%)} \\*
\end{longtable}}

\hypertarget{exact-optima-and-solver-agreement}{%
\subsection{3.5 Exact optima and solver agreement}\label{exact-optima-and-solver-agreement}}

The certified optimum came from enumeration on 634 of the 638 instances with candidates in both views and from CP-SAT with a proof of optimality on the remaining 4, all above 24 variables. The largest instance had 10 variables in the default setting and 42 in the permissive setting. dimod and neal returned the certified optimum on all 638 instances and simulated quantum annealing on 637 (Table 4); the exception is a 42-variable permissive instance of the main cohort at 960 px on which no simulated-quantum-annealing read reached the optimum. On the held-out quadratic sides at 1024 px, the median TTS99 was 0.143 s for dimod, 73 µs for neal and 0.873 s for simulated quantum annealing.

\needspace{29\baselineskip}

\textbf{Table 4. Exact recovery and cost of the three solvers.} Instances are patient-sides with candidates in both views; recovery counts the instances on which the best of 500 reads attains the certified optimum. TTS99 medians are over all instances of the row.

{\scriptsize\setstretch{1.0}\setlength{\tabcolsep}{2.6pt}\begin{longtable}[]{@{}
  >{\raggedright\arraybackslash\hspace{0pt}}p{(\columnwidth - 16\tabcolsep) * \real{0.0847}}
  >{\raggedright\arraybackslash\hspace{0pt}}p{(\columnwidth - 16\tabcolsep) * \real{0.1172}}
  >{\raggedright\arraybackslash\hspace{0pt}}p{(\columnwidth - 16\tabcolsep) * \real{0.1287}}
  >{\raggedright\arraybackslash\hspace{0pt}}p{(\columnwidth - 16\tabcolsep) * \real{0.1172}}
  >{\raggedright\arraybackslash\hspace{0pt}}p{(\columnwidth - 16\tabcolsep) * \real{0.1402}}
  >{\raggedright\arraybackslash\hspace{0pt}}p{(\columnwidth - 16\tabcolsep) * \real{0.0952}}
  >{\raggedright\arraybackslash\hspace{0pt}}p{(\columnwidth - 16\tabcolsep) * \real{0.0952}}
  >{\raggedright\arraybackslash\hspace{0pt}}p{(\columnwidth - 16\tabcolsep) * \real{0.0952}}
  >{\raggedright\arraybackslash\hspace{0pt}}p{(\columnwidth - 16\tabcolsep) * \real{0.1266}}@{}}
\toprule\noalign{}
\begin{minipage}[b]{\linewidth}\raggedright\hspace{0pt}
Cohort
\end{minipage} & \begin{minipage}[b]{\linewidth}\raggedright\hspace{0pt}
Inference size
\end{minipage} & \begin{minipage}[b]{\linewidth}\raggedright\hspace{0pt}
Setting
\end{minipage} & \begin{minipage}[b]{\linewidth}\raggedright\hspace{0pt}
Instances
\end{minipage} & \begin{minipage}[b]{\linewidth}\raggedright\hspace{0pt}
Largest (variables)
\end{minipage} & \begin{minipage}[b]{\linewidth}\raggedright\hspace{0pt}
dimod SA
\end{minipage} & \begin{minipage}[b]{\linewidth}\raggedright\hspace{0pt}
neal SA
\end{minipage} & \begin{minipage}[b]{\linewidth}\raggedright\hspace{0pt}
OpenJij SQA
\end{minipage} & \begin{minipage}[b]{\linewidth}\raggedright\hspace{0pt}
Median TTS99, dimod /~neal /~SQA (s)
\end{minipage} \\*
\midrule\noalign{}
\endhead
\bottomrule\noalign{}
\endlastfoot
Main & 1024 px & default & 73 & 8 & 73/73 & 73/73 & 73/73 & 0.0108 /~0.00004 /~0.222 \\*
Held-out & 1024 px & default & 47 & 10 & 47/47 & 47/47 & 47/47 & 0.0118 /~0.00007 /~0.233 \\*
Main & 960 px & default & 68 & 9 & 68/68 & 68/68 & 68/68 & 0.0048 /~0.00003 /~0.182 \\*
Held-out & 960 px & default & 45 & 9 & 45/45 & 45/45 & 45/45 & 0.0044 /~0.00002 /~0.178 \\*
Main & 1024 px & permissive & 130 & 24 & 130/130 & 130/130 & 130/130 & 0.0366 /~0.00013 /~0.478 \\*
Held-out & 1024 px & permissive & 87 & 40 & 87/87 & 87/87 & 87/87 & 0.0246 /~0.00012 /~0.367 \\*
Main & 960 px & permissive & 115 & 42 & 115/115 & 115/115 & 114/115 & 0.0213 /~0.00011 /~0.332 \\*
Held-out & 960 px & permissive & 73 & 30 & 73/73 & 73/73 & 73/73 & 0.0264 /~0.00010 /~0.343 \\*
\end{longtable}}

\hypertarget{comparison-with-classical-matching-rules}{%
\subsection{3.6 Comparison with classical matching rules}\label{comparison-with-classical-matching-rules}}

Table 5 reports the dual-view ground-truth overlap of the pairs selected by each method. On the held-out cohort at 1024 px, the exact QUBO optimum, the exact \(\gamma\) = 0 optimum, greedy assignment and Hungarian assignment selected pairs of which 26 of 46 overlapped ground truth in both views (56.5\%, 95\% CI 41.1--71.1\%); the highest-confidence pair reached 25 of 47 (53.2\%) and the lowest-geometry-cost pair 23 of 47 (48.9\%). On the main cohort the highest-confidence pair led (41 of 73, 56.2\%, against 37 of 76, 48.7\%, for the exact QUBO optimum), and at 960 px it led on the held-out cohort (26 of 45, 57.8\%, against 22 of 42, 52.4\%) and matched the exact optimum on the main cohort (57.4\% against 57.6\%). On the held-out quadratic sides, the QUBO and Hungarian selections had no discordant side (exact McNemar p = 1). Greedy and Hungarian assignment returned the exact QUBO optimum on 46 and 47 of the 47 held-out sides with candidates in both views (71 and 72 of 73 on the main cohort); in the permissive setting they did so on 75 and 78 of 87 held-out sides (107 and 112 of 130 on the main cohort). The Hungarian rule returned the exact \(\gamma\) = 0 optimum on every side at 1024 px in the default setting; it differed on one held-out side at 960 px and on 1 to 5 sides per run in the permissive setting. Figure 3 shows a held-out side on which every method selects the same pair.

\begin{figure}[htb]
\centering
\includegraphics[width=\linewidth,height=0.58\textheight,keepaspectratio]{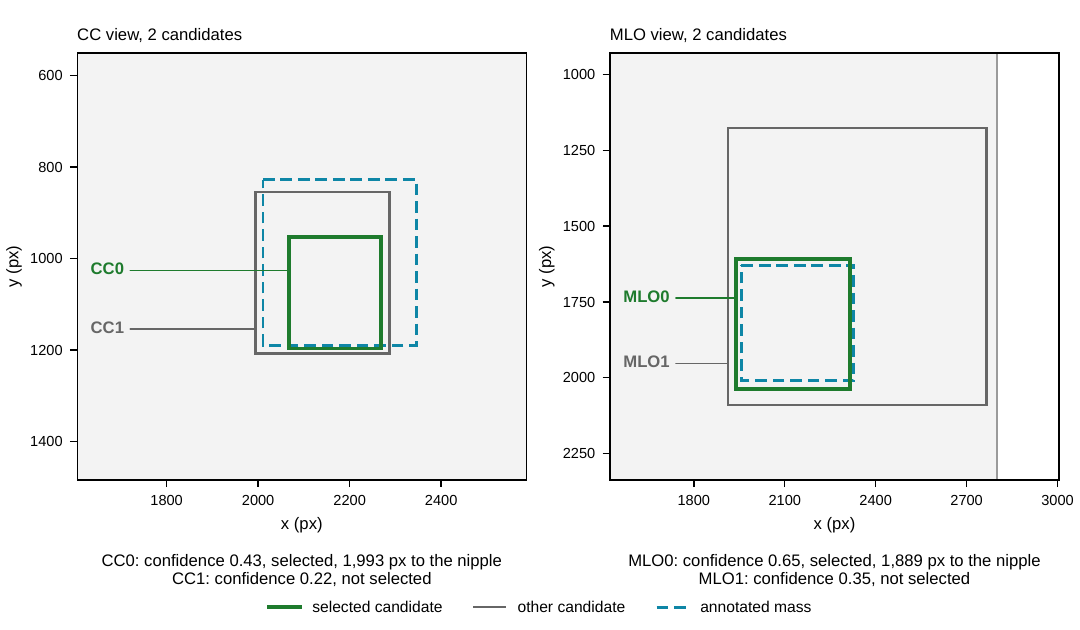}
\caption*{\textbf{Figure 3.} Worked example from the held-out cohort (1024 px, default setting): the first side, in study order, with two candidates per view whose exact optimum selects a pair overlapping the annotated mass in both views. Boxes are drawn at their image coordinates; no image data are shown. The exact optimum, the \(\gamma\) = 0 optimum and all five rules select CC0--MLO0 (detector confidence 0.43 and 0.65); the fixed boost raises both by 0.05. CC1 and MLO1 also overlap the mass and remain unselected under the one-to-one constraint. Distances to the nipple estimate, used by the consistency term: 1,993 and 1,889 px.}
\end{figure}

\needspace{21\baselineskip}

\textbf{Table 5. Dual-view ground-truth overlap of the selected pairs.} Default setting. Entries are pairs overlapping an annotated mass in both views over pairs selected; the interval is Clopper--Pearson.

{\footnotesize\setstretch{1.0}\setlength{\tabcolsep}{3.5pt}\begin{longtable}[]{@{}
  >{\raggedright\arraybackslash\hspace{0pt}}p{(\columnwidth - 10\tabcolsep) * \real{0.2670}}
  >{\raggedright\arraybackslash\hspace{0pt}}p{(\columnwidth - 10\tabcolsep) * \real{0.2011}}
  >{\raggedright\arraybackslash\hspace{0pt}}p{(\columnwidth - 10\tabcolsep) * \real{0.1330}}
  >{\raggedright\arraybackslash\hspace{0pt}}p{(\columnwidth - 10\tabcolsep) * \real{0.1330}}
  >{\raggedright\arraybackslash\hspace{0pt}}p{(\columnwidth - 10\tabcolsep) * \real{0.1330}}
  >{\raggedright\arraybackslash\hspace{0pt}}p{(\columnwidth - 10\tabcolsep) * \real{0.1330}}@{}}
\toprule\noalign{}
\begin{minipage}[b]{\linewidth}\raggedright\hspace{0pt}
Method
\end{minipage} & \begin{minipage}[b]{\linewidth}\raggedright\hspace{0pt}
Held-out, 1024 px (95\% CI)
\end{minipage} & \begin{minipage}[b]{\linewidth}\raggedright\hspace{0pt}
Held-out, 1024 px, mass in both views
\end{minipage} & \begin{minipage}[b]{\linewidth}\raggedright\hspace{0pt}
Main, 1024 px
\end{minipage} & \begin{minipage}[b]{\linewidth}\raggedright\hspace{0pt}
Held-out, 960 px
\end{minipage} & \begin{minipage}[b]{\linewidth}\raggedright\hspace{0pt}
Main, 960 px
\end{minipage} \\*
\midrule\noalign{}
\endhead
\bottomrule\noalign{}
\endlastfoot
QUBO, exact optimum & 26/46 (56.5\%), 41.1--71.1\% & 26/36 (72.2\%) & 37/76 (48.7\%) & 22/42 (52.4\%) & 34/59 (57.6\%) \\*
QUBO with \(\gamma\) = 0, exact optimum & 26/46 (56.5\%), 41.1--71.1\% & 26/36 (72.2\%) & 37/77 (48.1\%) & 23/44 (52.3\%) & 35/61 (57.4\%) \\*
Hungarian assignment & 26/46 (56.5\%), 41.1--71.1\% & 26/36 (72.2\%) & 37/77 (48.1\%) & 24/44 (54.5\%) & 35/61 (57.4\%) \\*
Greedy assignment & 26/46 (56.5\%), 41.1--71.1\% & 26/36 (72.2\%) & 37/77 (48.1\%) & 23/44 (52.3\%) & 35/61 (57.4\%) \\*
Highest-confidence pair & 25/47 (53.2\%), 38.1--67.9\% & 25/36 (69.4\%) & 41/73 (56.2\%) & 26/45 (57.8\%) & 39/68 (57.4\%) \\*
Lowest-unary-cost pair & 26/47 (55.3\%), 40.1--69.8\% & 26/36 (72.2\%) & 36/73 (49.3\%) & 24/45 (53.3\%) & 38/68 (55.9\%) \\*
Lowest-geometry-cost pair & 23/47 (48.9\%), 34.1--63.9\% & 23/36 (63.9\%) & 34/73 (46.6\%) & 23/45 (51.1\%) & 38/68 (55.9\%) \\*
\end{longtable}}

The unary cues carried the selection. Removing the geometry cue changed the match on 13 of 47 held-out sides with candidates in both views (27.7\%) and on 10 of 73 main-cohort sides; removing the consistency term changed no held-out side and 1 main-cohort side, A ∈ \{1, 2, 4\} changed no selection, and \(\gamma\) = 1 changed one side in each cohort. The threshold moved the selection most: \(\tau\) = 0.35 changed 25.5\% of held-out and 21.9\% of main-cohort sides, and \(\tau\) = 0.55 changed 10.6\% and 4.1\%.

\hypertarget{the-cross-view-signal-as-a-confidence-re-ranker}{%
\subsection{3.7 The cross-view signal as a confidence re-ranker}\label{the-cross-view-signal-as-a-confidence-re-ranker}}

On the held-out cohort (76 studies, 302 images, 156 annotated masses, 214 candidates), detector-only AUPRC was 0.457 (95\% CI 0.360 to 0.555; Table 6). With the pre-specified boost, the variants changed AUPRC by +0.0055 (V1), +0.0028 (V2) and +0.0098 (V3); every interval included zero (Holm-adjusted p = 0.342), against minimum detectable effects of 0.0105, 0.0072 and 0.0170. Tuning on the main cohort selected \(\delta\) = 0.10 for V1 and V2 and (\(\delta\), \(\delta\)′) = (0.02, 0.10) for V3, and the held-out differences were +0.0098, +0.0046 and +0.0093 (Holm-adjusted p 0.363 to 0.370). The paired intervals of V2 and V3 against V1 included zero in both settings. A two-sided gate shifts every unmatched candidate by the same amount, so V3 with (\(\delta\), \(\delta\)′) ranks candidates exactly as V1 with \(\delta\) + \(\delta\)′, and the pre-specified V3 and the tuned V1 coincide. Sensitivity was 0.577 at 0.5, 1, 2 and 4 FPPI for every variant: the detector returned 0.71 candidates per image, 124 of them false positives, so every candidate lies within the 0.5-FPPI budget of 151 false positives and the re-ranking reorders candidates without moving the operating point. At 960 px every AUPRC difference was at most 0.0017 in absolute value (Holm-adjusted p = 1), and sensitivity was 0.558 for every variant. None of keep-or-drop checks 1--3 held, so, as pre-specified, the cross-view signal is reported as a classical confidence adjustment.

\needspace{27\baselineskip}

\textbf{Table 6. Held-out detector AUPRC with and without cross-view re-ranking (1024 px).} Intervals from 2,000 study-level bootstrap resamples; MDE at two-sided \(\alpha\) = 0.05 and power 0.80; Holm adjustment across V1--V3 within each setting. V3 with (\(\delta\), \(\delta\)′) ranks candidates as V1 with \(\delta\) + \(\delta\)′.

{\scriptsize\setstretch{1.0}\setlength{\tabcolsep}{2.6pt}\begin{longtable}[]{@{}
  >{\raggedright\arraybackslash\hspace{0pt}}p{(\columnwidth - 16\tabcolsep) * \real{0.1308}}
  >{\raggedright\arraybackslash\hspace{0pt}}p{(\columnwidth - 16\tabcolsep) * \real{0.0952}}
  >{\raggedright\arraybackslash\hspace{0pt}}p{(\columnwidth - 16\tabcolsep) * \real{0.0837}}
  >{\raggedright\arraybackslash\hspace{0pt}}p{(\columnwidth - 16\tabcolsep) * \real{0.0952}}
  >{\raggedright\arraybackslash\hspace{0pt}}p{(\columnwidth - 16\tabcolsep) * \real{0.1036}}
  >{\raggedright\arraybackslash\hspace{0pt}}p{(\columnwidth - 16\tabcolsep) * \real{0.1506}}
  >{\raggedright\arraybackslash\hspace{0pt}}p{(\columnwidth - 16\tabcolsep) * \real{0.0837}}
  >{\raggedright\arraybackslash\hspace{0pt}}p{(\columnwidth - 16\tabcolsep) * \real{0.1056}}
  >{\raggedright\arraybackslash\hspace{0pt}}p{(\columnwidth - 16\tabcolsep) * \real{0.1517}}@{}}
\toprule\noalign{}
\begin{minipage}[b]{\linewidth}\raggedright\hspace{0pt}
Setting
\end{minipage} & \begin{minipage}[b]{\linewidth}\raggedright\hspace{0pt}
Variant
\end{minipage} & \begin{minipage}[b]{\linewidth}\raggedright\hspace{0pt}
\(\delta\)
\end{minipage} & \begin{minipage}[b]{\linewidth}\raggedright\hspace{0pt}
\(\delta\)′
\end{minipage} & \begin{minipage}[b]{\linewidth}\raggedright\hspace{0pt}
AUPRC (95\% CI)
\end{minipage} & \begin{minipage}[b]{\linewidth}\raggedright\hspace{0pt}
Difference from V0 (95\% CI)
\end{minipage} & \begin{minipage}[b]{\linewidth}\raggedright\hspace{0pt}
MDE
\end{minipage} & \begin{minipage}[b]{\linewidth}\raggedright\hspace{0pt}
Holm-adjusted p
\end{minipage} & \begin{minipage}[b]{\linewidth}\raggedright\hspace{0pt}
Sensitivity, 0.5--4 FPPI
\end{minipage} \\*
\midrule\noalign{}
\endhead
\bottomrule\noalign{}
\endlastfoot
pre-specified & V0 & --- & --- & 0.457 (0.360 to 0.555) & --- & --- & --- & 0.577 \\*
pre-specified & V1 & 0.05 & --- & 0.463 (0.362 to 0.562) & +0.0055 (−0.0014 to 0.0133) & 0.0105 & 0.342 & 0.577 \\*
pre-specified & V2 & 0.05 & --- & 0.460 (0.361 to 0.560) & +0.0028 (−0.0013 to 0.0086) & 0.0072 & 0.342 & 0.577 \\*
pre-specified & V3 & 0.05 & 0.05 & 0.467 (0.365 to 0.567) & +0.0098 (−0.0025 to 0.0215) & 0.0170 & 0.342 & 0.577 \\*
tuned on main cohort & V1 & 0.10 & --- & 0.467 (0.365 to 0.567) & +0.0098 (−0.0025 to 0.0215) & 0.0170 & 0.363 & 0.577 \\*
tuned on main cohort & V2 & 0.10 & --- & 0.462 (0.360 to 0.563) & +0.0046 (−0.0027 to 0.0126) & 0.0109 & 0.370 & 0.577 \\*
tuned on main cohort & V3 & 0.02 & 0.10 & 0.466 (0.364 to 0.567) & +0.0093 (−0.0043 to 0.0224) & 0.0195 & 0.370 & 0.577 \\*
\end{longtable}}

\hypertarget{mobile-unit-routing-the-formulation-decides}{%
\subsection{3.8 Mobile-unit routing: the formulation decides}\label{mobile-unit-routing-the-formulation-decides}}

On the single-site cells, where every model closes, the depot-free relaxation reaches optima of 1,441, 1,633 and 1,135, while the stated problem's proven optima are 2,899, 2,572 and 2,571, proven by the depot-corrected model and by R3 and matched exactly by R1 and R2. Table 7 gives the routing results for every cell.

\needspace{19\baselineskip}

\textbf{Table 7. Mobile-unit routing at the registered time limits.} Objectives and bounds are total distance; bold marks the best plan above single-site scale. The arc-based gap is measured from the best plan of R1, R2 and depot-corrected CP-SAT to the larger of the two CP-SAT bounds. The final gap is measured from the best plan of all arms to the bound of the route-based model, R3.

{\scriptsize\setstretch{1.0}\setlength{\tabcolsep}{2.6pt}\begin{longtable}[]{@{}
  >{\raggedright\arraybackslash\hspace{0pt}}p{(\columnwidth - 16\tabcolsep) * \real{0.1236}}
  >{\raggedright\arraybackslash\hspace{0pt}}p{(\columnwidth - 16\tabcolsep) * \real{0.0838}}
  >{\raggedright\arraybackslash\hspace{0pt}}p{(\columnwidth - 16\tabcolsep) * \real{0.0838}}
  >{\raggedright\arraybackslash\hspace{0pt}}p{(\columnwidth - 16\tabcolsep) * \real{0.1623}}
  >{\raggedright\arraybackslash\hspace{0pt}}p{(\columnwidth - 16\tabcolsep) * \real{0.1215}}
  >{\raggedright\arraybackslash\hspace{0pt}}p{(\columnwidth - 16\tabcolsep) * \real{0.0723}}
  >{\raggedright\arraybackslash\hspace{0pt}}p{(\columnwidth - 16\tabcolsep) * \real{0.1717}}
  >{\raggedright\arraybackslash\hspace{0pt}}p{(\columnwidth - 16\tabcolsep) * \real{0.1089}}
  >{\raggedright\arraybackslash\hspace{0pt}}p{(\columnwidth - 16\tabcolsep) * \real{0.0723}}@{}}
\toprule\noalign{}
\begin{minipage}[b]{\linewidth}\raggedright\hspace{0pt}
Scale /~seed
\end{minipage} & \begin{minipage}[b]{\linewidth}\raggedright\hspace{0pt}
R1 (OR-Tools + GLS)
\end{minipage} & \begin{minipage}[b]{\linewidth}\raggedright\hspace{0pt}
R2 (LKH-3)
\end{minipage} & \begin{minipage}[b]{\linewidth}\raggedright\hspace{0pt}
Depot-corrected CP-SAT, objective /~bound
\end{minipage} & \begin{minipage}[b]{\linewidth}\raggedright\hspace{0pt}
Bound of the relaxed CP-SAT model
\end{minipage} & \begin{minipage}[b]{\linewidth}\raggedright\hspace{0pt}
Arc-based gap
\end{minipage} & \begin{minipage}[b]{\linewidth}\raggedright\hspace{0pt}
R3, objective /~bound
\end{minipage} & \begin{minipage}[b]{\linewidth}\raggedright\hspace{0pt}
R3 time (s)
\end{minipage} & \begin{minipage}[b]{\linewidth}\raggedright\hspace{0pt}
Final gap
\end{minipage} \\*
\midrule\noalign{}
\endhead
\bottomrule\noalign{}
\endlastfoot
single 0 & 2,899 & 2,899 & 2,899 /~2,899 & 1,441 & 0.0\% & 2,899 /~2,899 & 0.1 & 0\% \\*
single 1 & 2,572 & 2,572 & 2,572 /~2,572 & 1,633 & 0.0\% & 2,572 /~2,572 & under 0.1 & 0\% \\*
single 2 & 2,571 & 2,571 & 2,571 /~2,571 & 1,135 & 0.0\% & 2,571 /~2,571 & under 0.1 & 0\% \\*
cluster 0 & 10,602 & \textbf{10,428} & 10,777 /~2,852 & 2,821 & 72.7\% & \textbf{10,428} /~10,428 & 0.4 & 0\% \\*
cluster 1 & 11,162 & \textbf{11,064} & 11,103 /~2,590 & 2,587 & 76.6\% & \textbf{11,064} /~11,064 & 0.6 & 0\% \\*
cluster 2 & 10,738 & \textbf{10,537} & 10,766 /~2,803 & 2,751 & 73.4\% & \textbf{10,537} /~10,537 & 0.5 & 0\% \\*
national 0 & 38,742 & \textbf{37,979} & 74,244 /~1,007 & 1,253 & 96.7\% & 38,049 /~37,686 & 109.4 & 0.77\% \\*
national 1 & 41,022 & \textbf{40,447} & 76,560 /~1,154 & 1,700 & 95.8\% & 40,453 /~40,236 & 46.7 & 0.52\% \\*
national 2 & 38,814 & 38,206 & 72,386 /~1,234 & none found & 96.8\% & \textbf{38,138} /~37,909 & 109.5 & 0.60\% \\*
\end{longtable}}

\textbf{Arc-based models.} With the two CP-SAT models the gap exceeds 1.0\% on six of the nine realistic cells, and the same holds under every other reading computed: the rule applied to the relaxed model as written (4.696\%, 7.541\% and 2.204\% at cluster scale), the best feasible objective against the relaxed-model bound alone, and against the depot-corrected bound alone. Both CP-SAT bounds are valid for the stated problem; on national seeds 0 and 1 the bound of the less constrained relaxed model progressed further within the time limit (1,253 and 1,700, against 1,007 and 1,154), which is why the best valid bound takes the larger of the two. One hour of CP-SAT on the cluster cells, beyond the registered limit, raises the depot-corrected bound by 3--7\% (2,852 → 2,982, 2,590 → 2,767, 2,803 → 2,888) and leaves every gap above 71\%.

\textbf{Route-based model.} Described by whole routes, the same instances close (Figure 4). The relaxation alone gives bounds of 10,379, 10,869 and 10,405 at cluster scale, 3.6 to 4.2 times the arc-based bounds, and of 37,686, 40,236 and 37,909 at national scale, 24 to 31 times. The six single-site and cluster cells are solved to proven optimality in at most 0.6 s each. At national scale the relaxation takes 1.0--1.3 s, and the best plans are within 0.77\%, 0.52\% and 0.60\% of its bound. R3 on its own, with the plans of its integer programme, meets the rule on every cell, with gaps of 0.95\%, 0.54\% and 0.60\% at national scale after 109, 47 and 110 s. All nine realistic cells are therefore at or below 1.0\%, and mobile-unit routing is classically certified.

\begin{figure}[htb]
\centering
\includegraphics[width=\linewidth,height=0.58\textheight,keepaspectratio]{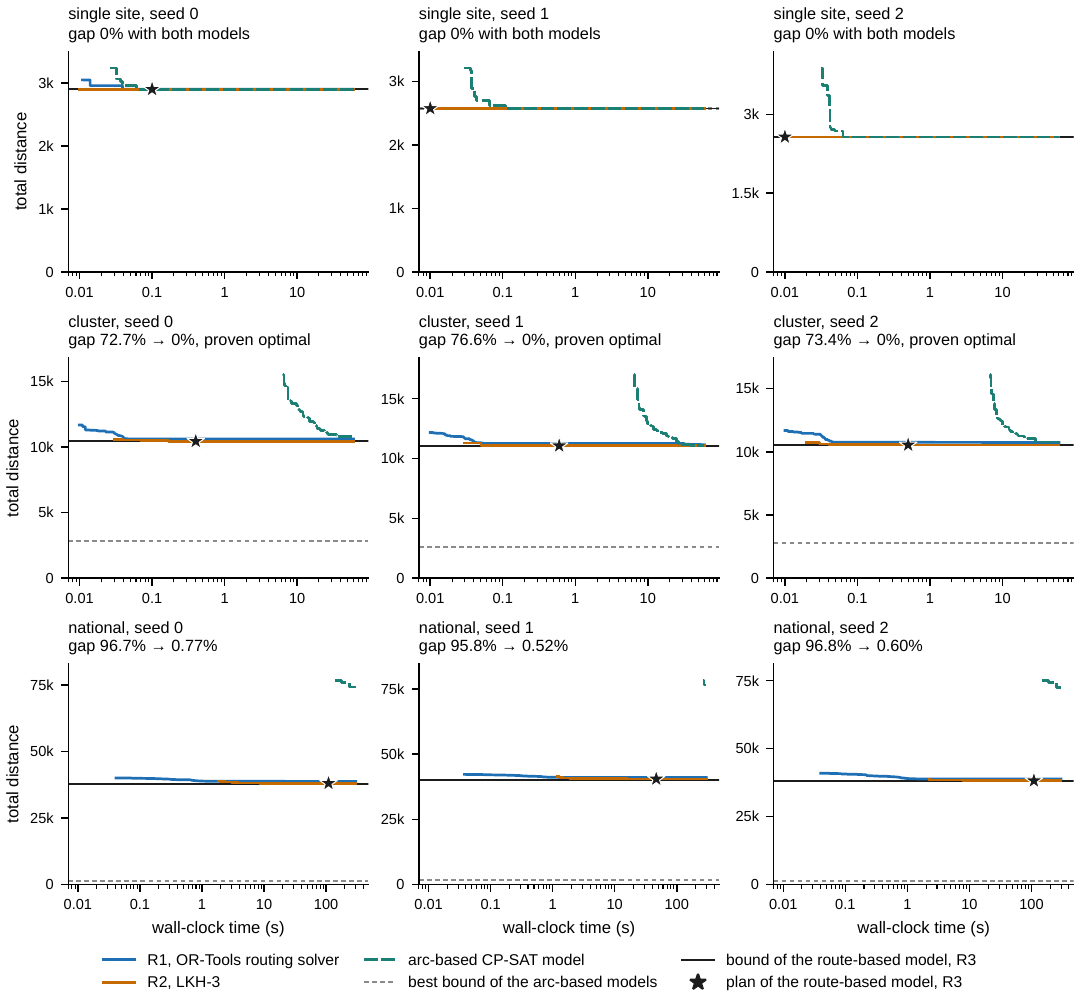}
\caption*{\textbf{Figure 4.} Mobile-unit routing at the registered time limits: best total distance found against wall-clock time for R1 (OR-Tools routing with guided local search), R2 (LKH-3) and the depot-corrected arc-based CP-SAT model, for each scale and seed. The dashed grey line is the best bound of the two arc-based models, the solid black line the bound of the route-based model R3, and the star the plan of R3 at the time it was reached. Panel titles give the gap of the best plan to the arc-based bound and, after the arrow, to the bound of the route-based model.}
\end{figure}

The heuristic plans were good all along; what was missing was the proof. R1 and R2 agree to within about 2\% at every scale, and LKH-3's plans turn out to be optimal on all three cluster cells and within 0.8\% of the bound at national scale, where R3 found a shorter plan on seed 2 (38,138 against 38,206). The released route lists, from a repeat run of R1 and R2, give identical R2 objectives in all nine cells and two slightly lower R1 objectives (cluster seed 2: 10,680; national seed 0: 38,614), with no change in any gap or outcome.

What decides here is the length of a route. A unit-day has at most four stops, so every feasible route can be priced exactly and the relaxation over routes is tight. The advantage shrinks as routes grow longer; branch-cut-and-price solvers are the classical reference for that case (Pessoa et al., 2020).

\hypertarget{discussion}{%
\section{4. Discussion}\label{discussion}}

\hypertarget{two-scales-two-readiness-profiles}{%
\subsection{4.1 Two scales, two readiness profiles}\label{two-scales-two-readiness-profiles}}

A quantum optimizer needs two things at once: an instance class hard enough that a better solution is worth something, and instances small enough to run on available hardware. The two scales of a screening service meet these conditions from opposite directions. In operations, national instances are large enough to need substantial hardware (9,388 to 120,000 QUBO variables, 51 to 667 times the reference clique ceilings) and are solved to proven optimality, or to within 1\% of it, in seconds to minutes. In the per-exam pipeline, instances fit comfortably inside any ceiling and are small enough to be solved exactly; the three classical solvers recover the certified optimum on 637 of 638 instances, removing the quadratic term changed the selected match on 1 of 120 sides, and the best classical rule equalled or exceeded the full QUBO in dual-view ground-truth overlap at 1024 px. The per-exam instance size is set by anatomy rather than by technology: an exam contains few mutually ambiguous lesions, so the correspondence problem has a handful of binary variables.

The two findings together show where screening optimization is already settled by classical solvers, and they narrow the search for the place where a better optimizer could matter. Size alone did not open a gap: with the standard method of its problem class, each of the five problems also comes to within 0.7\% of a proven bound at sizes beyond a national service. Two directions follow. The first is richer versions of the same operations problems, such as routing with longer routes, several depots or uncertain demand. The second is the permissive candidate setting of the per-exam problem, in which the quadratic term is active on 22.5--29.0\% of the sides at 1024 px. In each of them the first test is the strongest classical method for the problem class.

\hypertarget{formulation-comes-before-hardware}{%
\subsection{4.2 Formulation comes before hardware}\label{formulation-comes-before-hardware}}

Mobile-unit routing looked like the hard candidate of this benchmark. Judged by the arc-based models, gaps of 72.7--96.8\% would have made it the first target for a quantum optimizer, and an earlier version of this analysis, without the route-based model, left it open. The instances did not change; the formulation did, and the proven gap at national scale fell by a factor of more than 100. Site location beyond national scale tells the same story: gaps of 4.9--6.6\% became gaps of 0.17--0.25\% once a method made for the p-median problem was used. A gap that a strong general-purpose solver cannot close is therefore weak evidence that an instance is hard. Before an instance is called hard, and before hardware time is planned for it, the strongest known formulation of its problem class has to be tried. This benchmark gives a measured example of that step, with instances, bounds and certificates that others can check.

\hypertarget{position-within-the-ibmpasqal-framework}{%
\subsection{4.3 Position within the IBM/Pasqal framework}\label{position-within-the-ibmpasqal-framework}}

The framework's validation route for scorable problems applies cleanly to Arm A: a certified optimality gap is a self-verifying answer, so criterion (i) is met by construction, and criterion (ii) can be examined only where the best known classical methods leave a gap; at realistic scale none of the five benchmarked problems leaves more than 1\%. Its requirement that claims be stated relative to the best known classical methods is what made the routing baselines necessary: CP-SAT is not the reference method for vehicle routing, the field-standard routers supplied near-optimal plans, and the route-based model supplied the proof (Section 3.8). The framework's first best practice, the \emph{``definition of standardized benchmark problems jointly with classical experts to ensure relevance and fairness''} (Lanes et al., 2025), is the practice this study implements; the released generators form a health-operations instance family built on the pattern of the quantum optimization benchmark library (Koch et al., 2025), with the decision rule and the reporting metrics fixed before the runs.

\hypertarget{what-the-results-mean-for-a-screening-programme}{%
\subsection{4.4 What the results mean for a screening programme}\label{what-the-results-mean-for-a-screening-programme}}

Three points are practical. First, the planning problems of a national service can be solved now. With open-source solvers (OR-Tools and HiGHS) on one computer, every national instance of the five problems was solved within five minutes to a proven optimum or to within 1\% of the best possible value. Second, the certificate has a use of its own: a planner who knows that a roster or a route plan is within 1\% of the best possible one can stop looking for a better plan and turn to the assumptions behind it, such as demand, leave, travel times and the number of sites. Third, the instances come from published statistics, so a programme that wants to rely on these results first repeats the benchmark on its own records, for which the generator, the rule and the models are ready.

For quantum optimization, Qanary has formulated its screening-operations problems in QUBO form, tested these forms against proven optima, and measured, for each problem, the classical solve time and the size against reference annealer clique ceilings. When hardware or algorithms cross the relevant thresholds, the benchmark can be re-run in days, with the certified classical optima as the reference. Readiness here means that formulations, instances and acceptance criteria are already in place for that comparison.

\hypertarget{implications-for-cross-view-matching}{%
\subsection{4.5 Implications for cross-view matching}\label{implications-for-cross-view-matching}}

The per-exam results answer the falsification rule fixed before the first runs. In the default setting, Hungarian assignment returned the exact QUBO optimum on all 47 held-out sides with candidates in both views and on 72 of 73 main-cohort sides, so the correspondence problem is not hard enough at this scale for a better optimizer to change the matches. The permissive setting, in which the rules miss the optimum on 10\% to 18\% of sides, is the regime that this rule points to next, together with the multi-lesion sides where pairwise consistency can matter most.

The transferable findings concern the matching signal and where it can act. The detector's own confidence is a stronger cross-view cue than hand-crafted geometry on both cohorts (56.2\% against 46.6\% on the main cohort, 53.2\% against 48.9\% held-out), and the full unary cost with an assignment constraint matches it on the held-out cohort (56.5\%) but not on the main cohort (48.7\%). In the default setting, 127 of 200 main-cohort sides (63.5\%) and 104 of 151 held-out sides (68.9\%) had no candidate in at least one view, and 63 of those 104 held-out sides have no annotated mass. Cross-view information therefore acts on the sides where both views carry candidates, about a third of all sides, and extending two-view candidate generation is the step that most widens its reach. At the evaluated operating point every candidate lies within a 0.5-FPPI budget, so re-ranking changes the order of candidates but not the sensitivity; its value is to be measured at operating points where the false-positive budget binds.

\hypertarget{relation-to-quantum-computer-vision}{%
\subsection{4.6 Relation to quantum computer vision}\label{relation-to-quantum-computer-vision}}

Graph matching, permutation synchronization and related problems have been posed as QUBOs and run on annealers (Birdal et al., 2021; Yurtsever et al., 2022), and the per-exam formulation here descends directly from that line. Those studies established these formulations on annealing hardware at the sizes current devices support. The present results carry the formulation to medical imaging and characterize it on a clinical instance distribution whose size is set by anatomy rather than by benchmark design.

\hypertarget{limitations-and-future-work}{%
\subsection{4.7 Limitations and future work}\label{limitations-and-future-work}}

\begin{enumerate}
\def\labelenumi{\arabic{enumi}.}
\tightlist
\item
  \textbf{Operational data.} The operations instances are generated from published Saudi screening statistics and structural assumptions, so their hardness is a property of the generator; validating the benchmark on operational records is the main next step for Arm A.
\item
  \textbf{Methods added later.} The route-based routing model and the location method for cells beyond national scale were chosen after the first results were known. Their acceptance tests were fixed before the runs, and their bounds are confirmed by separate checks. The national routing optima are bracketed to within 0.8\%, not closed. The certificate holds for the stated problem: one depot, short unit-days, known distances and one visit per stop and week. Longer routes, several depots, time windows and uncertain demand are the variants to measure next.
\item
  \textbf{Statistical scope.} Arm A used three seeds per cell and one CP-SAT configuration, which suits a certificate endpoint, and seven candidates were assessed analytically. On the held-out cohort of 76 studies, the minimum detectable AUPRC difference for the fixed boost is 0.0105; detecting a difference of 0.005 at the same power would need about 340 held-out studies at the observed variance, which a multi-site cohort can provide.
\item
  \textbf{Hardware execution.} The reference ceilings are computed on graphs without missing qubits, and no device was used. The per-exam instances (at most 10 variables in the default setting and 42 in the permissive setting) and the single-site instances of double reading (152 QUBO variables) and routing (180) all come with proven optima, so a hardware execution of the largest ones, with device-level embedding to complement the reference ceilings, is the direct next step; on the per-exam side, the permissive and multi-lesion sides are the natural targets.
\end{enumerate}

\hypertarget{conclusion}{%
\section{5. Conclusion}\label{conclusion}}

This benchmark maps instance hardness across the two scales of a breast-cancer screening service. In operations, all five benchmarked candidates are classically certified at national scale, and their certified optima and bounds are a ready reference for validating any new solver, classical or quantum. Mobile-unit routing is the instructive case: it looked open while routes were described by their arcs and was certified once whole routes became the variables, so the formulation has to be settled before an instance is called hard. Per exam, the quadratic consistency term could act on 7 of 200 patient-sides and 7 of 151 held-out sides, removing it changed the selected match on 1 of 120 sides, Hungarian assignment reached the exact optimum on every held-out side, and the best classical rule equalled or exceeded the full QUBO in dual-view ground-truth overlap (56.5\% for both on the held-out cohort; 56.2\% for detector confidence alone against 48.7\% on the main cohort); detector confidence and assignment rules are therefore the baseline that a geometry-aware quadratic term must exceed as detection improves. The released generators, formulations and size-to-ceiling factors make this benchmark repeatable as hardware and algorithms advance. The next measurement is a device run of the smallest single-site and per-exam instances, whose optima are already proven.

\hypertarget{data-and-code-availability}{%
\section{6. Data and code availability}\label{data-and-code-availability}}

This is version 2 of the preprint arXiv:2612.08813. Version 1 (5 December 2026) had the title `Instance hardness and hardware readiness for quantum optimization in breast-cancer screening: a pre-specified benchmark at operations and per-exam scale' and left mobile-unit routing open. The route-based result, the tested QUBO forms and the completed per-exam evaluation on two cohorts are new.

The instance generator and benchmark harness, the table and figure scripts, the raw and re-run result records, the routing baselines with their run records and route lists, the route-based routing model with its plans, dual certificates and independent checks, the program that sizes and tests the QUBO forms, the software versions, and the parameter sheet with one published source per parameter will be released on acceptance as a versioned archive on Zenodo, with code under the MIT licence and data and documents under CC BY 4.0. The Arm B release will contain the analysis script with its tests, the acceptance checks, the per-side outputs of every run and setting, and the scripts that produce Tables 3--6 and Figures 2 and 3; the exported detector candidates (boxes, confidences and appearance embeddings), which derive from VinDr-Mammo images, will be shared with researchers who have access to the dataset. VinDr-Mammo is available from PhysioNet to registered users who sign its data use agreement (Pham et al., 2022); no image or annotation is redistributed, and the analysis reads the annotations from the user's own copy of the dataset.

\hypertarget{ethics}{%
\section{Ethics}\label{ethics}}

Arm A uses synthetic instances generated from published statistics. Arm B uses the public, de-identified VinDr-Mammo dataset under its data use agreement. No new patient data were collected and no ethics approval was required.

\hypertarget{author-contributions}{%
\section{Author contributions}\label{author-contributions}}

A.T.: software, investigation, validation, writing -- review and editing. R.S.: investigation, software, data curation, writing -- review and editing. M.Y.E.H.: conceptualization, methodology, formal analysis, supervision, writing -- original draft, writing -- review and editing.

\hypertarget{competing-interests}{%
\section{Competing interests}\label{competing-interests}}

All authors are employees of Qanary Inc., a company developing mammography screening software. M.Y.E.H. and A.T. hold shares in the company and are named inventors on a pending US patent application (no. 19/876,140) concerning input-integrity gating. The authors declare no other competing interests.

\hypertarget{acknowledgements}{%
\section{Acknowledgements}\label{acknowledgements}}

The authors thank the creators and maintainers of the VinDr-Mammo dataset and of the open-source solvers used in this work.

\hypertarget{funding}{%
\section{Funding}\label{funding}}

This work was supported by Qanary Inc.~internal funds.

\hypertarget{declaration-of-generative-ai-and-ai-assisted-technologies-in-the-manuscript-preparation-process}{%
\section{Declaration of generative AI and AI-assisted technologies in the manuscript preparation process}\label{declaration-of-generative-ai-and-ai-assisted-technologies-in-the-manuscript-preparation-process}}

During the preparation of this work the authors used Claude (Anthropic) to draft and edit text, to restructure author-written text, to check references and quoted numbers, and to prepare the submission files. After using this tool, the authors reviewed and edited the content as needed and take full responsibility for the content of the published article.

\section*{References}
{\small\setstretch{1.0}\begin{list}{}{\setlength{\leftmargin}{1.6em}\setlength{\itemindent}{-1.6em}\setlength{\itemsep}{2pt}\setlength{\parsep}{0pt}}
\item Balinski, M.L., Quandt, R.E., 1964. On an integer program for a delivery problem. Oper. Res. 12, 300--304. \url{https://doi.org/10.1287/opre.12.2.300}
\item Birdal, T., Golyanik, V., Theobalt, C., Guibas, L., 2021. Quantum permutation synchronization, in: 2021 IEEE/CVF Conference on Computer Vision and Pattern Recognition (CVPR), pp.~13117--13128. \url{https://doi.org/10.1109/CVPR46437.2021.01292}
\item Boothby, K., Bunyk, P., Raymond, J., Roy, A., 2020. Next-generation topology of D-Wave quantum processors. arXiv preprint arXiv:2003.00133. \url{https://arxiv.org/abs/2003.00133}
\item Burke, E.K., De Causmaecker, P., Vanden Berghe, G., Van Landeghem, H., 2004. The state of the art of nurse rostering. J. Sched. 7, 441--499. \url{https://doi.org/10.1023/B:JOSH.0000046076.75950.0b}
\item Ceschia, S., Rosati, R.M., Schaerf, A., Smet, P., Vanden Berghe, G., Zanazzo, E., 2025. The Integrated Healthcare Timetabling competition 2024. Oper. Res. Data Anal. Logist. 45, 200481. \url{https://doi.org/10.1016/j.ordal.2025.200481}
\item Clopper, C.J., Pearson, E.S., 1934. The use of confidence or fiducial limits illustrated in the case of the binomial. Biometrika 26, 404--413. \url{https://doi.org/10.1093/biomet/26.4.404}
\item Costa, L., Contardo, C., Desaulniers, G., 2019. Exact branch-price-and-cut algorithms for vehicle routing. Transp. Sci. 53, 946--985. \url{https://doi.org/10.1287/trsc.2018.0878}
\item D-Wave Quantum Inc., 2025. Performance gains in the D-Wave Advantage2 system at the 4,400-qubit scale. White paper. \url{https://www.dwavequantum.com/resources/white-paper/performance-gains-in-the-d-wave-advantage2-system-at-the-4-400-qubit-scale/} (accessed 26 December 2026).
\item D-Wave Systems, 2026. Ocean software: dimod 0.12.23, dwave-samplers 1.8.0 with the dwave-neal 0.6.0 interface, minorminer 0.2.23 and dwave-networkx 0.8.19 {[}software{]}. \url{https://github.com/dwavesystems/dwave-ocean-sdk}
\item de Araujo, T.G., Penna, P.H.V., Souza, M.J.F., 2023. An hybrid NSGA-II algorithm for the bi-objective mobile mammography unit routing problem, in: Artificial Intelligence and Soft Computing, Lecture Notes in Computer Science. Springer, pp.~339--351. \url{https://doi.org/10.1007/978-3-031-42505-9_29}
\item de Campos, M.V.A., de Assis, R.S.L., Souza, M.J.F., de Siqueira, E.C., Silva, M.A.L., de Souza, S.R., 2024. Multi-objective mammography unit location--allocation problem: a case study. Oper. Res. Health Care 41, 100430. \url{https://doi.org/10.1016/j.orhc.2024.100430}
\item Efron, B., Tibshirani, R.J., 1993. An Introduction to the Bootstrap. Chapman \& Hall, New York. \url{https://doi.org/10.1007/978-1-4899-4541-9}
\item Glover, F., Kochenberger, G., Hennig, R., Du, Y., 2022. Quantum bridge analytics I: a tutorial on formulating and using QUBO models. Ann. Oper. Res. 314, 141--183. \url{https://doi.org/10.1007/s10479-022-04634-2}
\item Helsgaun, K., 2000. An effective implementation of the Lin--Kernighan traveling salesman heuristic. Eur. J. Oper. Res. 126, 106--130. \url{https://doi.org/10.1016/S0377-2217(99)00284-2}
\item Helsgaun, K., 2017. An extension of the Lin-Kernighan-Helsgaun TSP solver for constrained traveling salesman and vehicle routing problems. Technical report, Roskilde University, Roskilde, Denmark.
\item Holm, S., 1979. A simple sequentially rejective multiple test procedure. Scand. J. Stat. 6, 65--70.
\item Huangfu, Q., Hall, J.A.J., 2018. Parallelizing the dual revised simplex method. Math. Program. Comput. 10, 119--142. \url{https://doi.org/10.1007/s12532-017-0130-5}
\item Ikeda, K., Nakamura, Y., Humble, T.S., 2019. Application of quantum annealing to nurse scheduling problem. Sci. Rep.~9, 12837. \url{https://doi.org/10.1038/s41598-019-49172-3}
\item Jeong, S.-G., Cong Mai, D., Noh, D.-I., Pham, Q.-V., Hwang, W.-J., 2026. Embedding-aware noise modeling of quantum annealing. Quantum Inf. Process. 25, 315. \url{https://doi.org/10.1007/s11128-026-05293-z}
\item Jocher, G., Qiu, J., 2024. Ultralytics YOLO11 {[}software{]}. \url{https://github.com/ultralytics/ultralytics}
\item Koch, T., et al., 2025. Quantum optimization benchmark library: the intractable decathlon. arXiv preprint arXiv:2504.03832. \url{https://arxiv.org/abs/2504.03832}
\item Kuhn, H.W., 1955. The Hungarian method for the assignment problem. Nav. Res. Logist. Q. 2, 83--97. \url{https://doi.org/10.1002/nav.3800020109}
\item Lanes, O., et al., 2025. A framework for quantum advantage. arXiv preprint arXiv:2506.20658. \url{https://arxiv.org/abs/2506.20658}
\item Lucas, A., 2014. Ising formulations of many NP problems. Front. Phys. 2, 5. \url{https://doi.org/10.3389/fphy.2014.00005}
\item McNemar, Q., 1947. Note on the sampling error of the difference between correlated proportions or percentages. Psychometrika 12, 153--157. \url{https://doi.org/10.1007/BF02295996}
\item Nguyen, H.T., Nguyen, H.Q., Pham, H.H., Lam, K., Le, L.T., Dao, M., Vu, V., 2023. VinDr-Mammo: a large-scale benchmark dataset for computer-aided diagnosis in full-field digital mammography. Sci. Data 10, 277. \url{https://doi.org/10.1038/s41597-023-02100-7}
\item OpenJij, 2026. OpenJij: a framework for the Ising model and QUBO, version 0.12.2 {[}software{]}. \url{https://github.com/OpenJij/OpenJij}
\item Perron, L., Furnon, V., 2026. OR-Tools, version 9.15.6755 {[}software{]}. Google. \url{https://developers.google.com/optimization}
\item Pessoa, A., Sadykov, R., Uchoa, E., Vanderbeck, F., 2020. A generic exact solver for vehicle routing and related problems. Math. Program. 183, 483--523. \url{https://doi.org/10.1007/s10107-020-01523-z}
\item {[}dataset{]} Pham, H.H., Nguyen Trung, H., Nguyen, H.Q., 2022. VinDr-Mammo: a large-scale benchmark dataset for computer-aided detection and diagnosis in full-field digital mammography, version 1.0.0. PhysioNet. \url{https://doi.org/10.13026/br2v-7517}
\item Verter, V., Lapierre, S.D., 2002. Location of preventive health care facilities. Ann. Oper. Res. 110, 123--132. \url{https://doi.org/10.1023/A:1020767501233}
\item Yurtsever, A., Birdal, T., Golyanik, V., 2022. Q-FW: a hybrid classical-quantum Frank--Wolfe for quadratic binary optimization, in: Computer Vision -- ECCV 2022, Lecture Notes in Computer Science. Springer, pp.~352--369. \url{https://doi.org/10.1007/978-3-031-20050-2_21}
\end{list}}

\begin{landscape}
\hypertarget{appendix-a.-the-twelve-benchmark-candidates}{%
\section{Appendix A. The twelve benchmark candidates}\label{appendix-a.-the-twelve-benchmark-candidates}}

\textbf{Table A1. Twelve candidates, with the national-scale instance size, the classical method and the outcome.} The size-to-ceiling factor uses the Pegasus P16 clique ceiling of 180 variables: it is computed from the QUBO variables of Table 2 for rows 1 to 5 and from the size range shown for the analytical assessments. The result for row 2 includes the reproduction run.

{\scriptsize\setstretch{1.0}\setlength{\tabcolsep}{2.6pt}\begin{longtable}[]{@{}
  >{\raggedright\arraybackslash\hspace{0pt}}p{(\columnwidth - 16\tabcolsep) * \real{0.0240}}
  >{\raggedright\arraybackslash\hspace{0pt}}p{(\columnwidth - 16\tabcolsep) * \real{0.1206}}
  >{\raggedright\arraybackslash\hspace{0pt}}p{(\columnwidth - 16\tabcolsep) * \real{0.1070}}
  >{\raggedright\arraybackslash\hspace{0pt}}p{(\columnwidth - 16\tabcolsep) * \real{0.1109}}
  >{\raggedright\arraybackslash\hspace{0pt}}p{(\columnwidth - 16\tabcolsep) * \real{0.1297}}
  >{\raggedright\arraybackslash\hspace{0pt}}p{(\columnwidth - 16\tabcolsep) * \real{0.1304}}
  >{\raggedright\arraybackslash\hspace{0pt}}p{(\columnwidth - 16\tabcolsep) * \real{0.1952}}
  >{\raggedright\arraybackslash\hspace{0pt}}p{(\columnwidth - 16\tabcolsep) * \real{0.0649}}
  >{\raggedright\arraybackslash\hspace{0pt}}p{(\columnwidth - 16\tabcolsep) * \real{0.1174}}@{}}
\toprule\noalign{}
\begin{minipage}[b]{\linewidth}\raggedright\hspace{0pt}
\#
\end{minipage} & \begin{minipage}[b]{\linewidth}\raggedright\hspace{0pt}
Candidate
\end{minipage} & \begin{minipage}[b]{\linewidth}\raggedright\hspace{0pt}
Formulation
\end{minipage} & \begin{minipage}[b]{\linewidth}\raggedright\hspace{0pt}
Realistic national size
\end{minipage} & \begin{minipage}[b]{\linewidth}\raggedright\hspace{0pt}
Binary variables
\end{minipage} & \begin{minipage}[b]{\linewidth}\raggedright\hspace{0pt}
Classical method
\end{minipage} & \begin{minipage}[b]{\linewidth}\raggedright\hspace{0pt}
Result at national scale
\end{minipage} & \begin{minipage}[b]{\linewidth}\raggedright\hspace{0pt}
Size-to-ceiling factor (vs 180)
\end{minipage} & \begin{minipage}[b]{\linewidth}\raggedright\hspace{0pt}
Outcome
\end{minipage} \\*
\midrule\noalign{}
\endhead
\bottomrule\noalign{}
\endlastfoot
1 & Radiologist shift rostering & CP /~MIP & 69 readers x 28 d & 3,864 & CP-SAT & optimal, 0.28--0.41 s (3 seeds) & 52.2x & Classically certified \\*
2 & Screening-site /~mobile-unit location & p-median MIP & 600 sites, 3,000 demand pts & 75,600 & CP-SAT & 2/3 optimal, worst gap 0.16\% (reproduction run: 3/3 optimal, seed 1 in 287.5 s) & 420.0x & Classically certified \\*
3 & Double-reading assignment & Generalized assignment & 800 exams/day, 69 readers & 55,200 & CP-SAT & optimal, 3.4--4.7 s (3 seeds) & 309.8x & Classically certified \\*
4 & Multi-site matched-cohort selection & Matching MIP & 5,000 candidates & \textasciitilde30,000 & CP-SAT & optimal, 2.7--2.8 s (3 seeds) & 166.4x--168.2x & Classically certified \\*
5 & Mobile-unit routing & Capacitated VRP, one-week plan & 300 stops, 20 units, 5 d & 3.36--3.76M (arc-based); 19,431--23,406 (routes generated) & Set partitioning with column generation; LKH-3 & gaps 0.52--0.77\% (3 seeds); cluster scale optimal, 0.4--0.6 s & 666.7x & Classically certified \\*
6 & Appointment and recall scheduling & MIP /~CP & \textasciitilde800 bookings/day & \textasciitilde55,000 & CP-SAT & Analytical: strictly easier than \#3, which closed in seconds & \textasciitilde306x & Classically tractable (analytical) \\*
7 & Reader workload balancing & Load balancing & 69 readers, 20 clusters & \textasciitilde1,400 & CP-SAT & Analytical: same family as \#3; the binding constraint is that there are 69 subspecialists, not the combinatorics & \textasciitilde8x & Classically tractable (analytical) \\*
8 & Annotation-budget allocation & Submodular + knapsack & 10k--1M studies & 10k--1M & Lazy greedy & Analytical: (1−1/e) guarantee, near-linear runtime & 56x--5,556x & Classically tractable (analytical) \\*
9 & Model /~ensemble selection & QUBO & 10--200 models & 10--200 & CP-SAT /~brute force & Analytical: solved in milliseconds; at most about the size of the reference clique ceilings & ≤1.1x & Classically tractable (analytical) \\*
10 & Mixed-precision quantization & Integer program /~QUBO & 50--200 layers & 50--200 & Greedy /~small ILP & Analytical: solved once, offline, no time pressure & ≤1.1x & Classically tractable (analytical) \\*
11 & DBT angular sampling design & D-optimal design & 9--25 of a few hundred angles & few hundred & Greedy (submodular) & Analytical: binding constraints are dose and reconstruction, not combinatorics & \textasciitilde2x & Classically tractable (analytical) \\*
12 & Risk-stratified screening interval & Constrained MDP /~LP & tens of strata & small & LP & Analytical: hardness is in estimating transitions, i.e.~epidemiology & \textless1x & Classically tractable (analytical) \\*
\end{longtable}}
\end{landscape}
\clearpage
\begin{center}
{\Large\bfseries Supplementary material\par}
\end{center}

Note S1 writes out the five benchmarked models. Note S2 gives their QUBO forms with their sizes (Table S1), and Note S3 the tests of these forms. Note S4 describes the route-based routing model and its certificate (Table S2). Note S5 reports the cells beyond national scale (Table S3).

\hypertarget{note-s1.-the-five-benchmarked-models}{%
\section{Note S1. The five benchmarked models}\label{note-s1.-the-five-benchmarked-models}}

Instances are drawn from the default random generator of numpy. The seed is an offset plus 0, 1 or 2; the offsets are 1000 (rostering), 2000 (location), 3000 (double reading), 4000 (matched cohorts) and 5000 (routing). Sizes are listed in the order single site, cluster, national, beyond national. ⌊a⌋ and ⌈a⌉ round down and up.

\textbf{Radiologist rostering.} R = 8, 40, 69 or 300 readers, 28 days, two reading sessions a day. A share of 35\% of the readers, at least three, is accredited. The demand n(d,s) of session s on day d is a Poisson number with mean max(1, ⌊R/6⌋), at least 1 and at most max(1, ⌊R/3⌋). A reader is on leave on a given day with probability 0.15 and prefers that day off with probability 0.30. Variables: x(r,d,s) = 1 if reader r works session s of day d; u(d,s) = 1 if a locum covers a session without an accredited reader; H and L are the highest and lowest number of sessions of any reader.

\begin{itemize}
\tightlist
\item
  Minimize 10 (H − L) + number of sessions worked on days preferred off + 50 \(\sum\) u(d,s).
\item
  \(\sum_{r}\) x(r,d,s) = n(d,s) for every session; \(\sum\) over accredited readers of x(r,d,s) + u(d,s) ≥ 1.
\item
  At most one session per reader and day; none on leave; at most five sessions in any six consecutive days, for windows that start on days 1 to 22.
\item
  L ≤ sessions of reader r ≤ H ≤ 16 for every reader.
\end{itemize}

\textbf{Screening-site location.} M demand points, N candidate sites, p sites to open: (200, 55, 5), (800, 200, 20), (3,000, 600, 60) or (8,000, 1,500, 150). Points are uniform in a square of side 1,000. Demand point i has a weight w(i) between 50 and 4,999 and is served by one of its 25 nearest sites, N(i), at cost c(i,j) = distance × w(i) / 100, rounded to an integer. Variables: y(j) = 1 if site j is open; x(i,j) = 1 if site j serves point i.

\begin{itemize}
\tightlist
\item
  Minimize \(\sum\) c(i,j) x(i,j).
\item
  \(\sum_{j}\) x(i,j) = 1 for every point; x(i,j) ≤ y(j); \(\sum_{j}\) y(j) = p.
\end{itemize}

\textbf{Double-reading assignment.} E exams and R readers: (40, 3), (200, 15), (800, 69) or (4,000, 200). A share of 35\% of the readers, at least two, is accredited. An exam needs an accredited reader with probability 0.25 and takes t(e) = 4 to 11 minutes per reading. The capacity of a reader is C = ⌊1.25 × 2 \(\sum\) t(e) / R⌋ minutes. Variables: x(e,r) = 1 if reader r reads exam e; T is the longest workload.

\begin{itemize}
\tightlist
\item
  Minimize T.
\item
  \(\sum_{r}\) x(e,r) = 2 for every exam; \(\sum\) over accredited readers of x(e,r) ≥ 1 where one is needed; \(\sum_{e}\) t(e) x(e,r) ≤ T ≤ C for every reader.
\end{itemize}

\textbf{Matched-cohort selection.} 500, 2,000, 5,000 or 20,000 women, each a case with probability 0.5, with an age of 40 to 74 years, one of four density categories and one of 20 sites. A case can be matched to a control of the same density whose age differs by at most three years; at most 12 such controls, drawn at random, are kept per case. The target is 50, 200, 300 or 1,000 pairs, or the number of cases with a possible control if this is smaller. Variable: z(i,j) = 1 if case i is matched to control j.

\begin{itemize}
\tightlist
\item
  Minimize the sum of the age differences of the selected pairs.
\item
  Every case and every control is used at most once; the number of pairs equals the target; at most ⌈1.6 × target / 20⌉ pairs come from one site (the site of the case).
\end{itemize}

\textbf{Mobile-unit routing.} K stops, U units and five days: (12, 1), (60, 5), (300, 20) or (600, 40). Stops are uniform in a square of side 600 with the depot at its centre, and distances d are rounded to integers. A unit-day visits at most Q = ⌊K / (5U)⌋ + 1 stops, that is 3, 3, 4 and 4.

\begin{itemize}
\tightlist
\item
  Minimize the total distance of all unit-days, each starting and ending at the depot.
\item
  Every stop is visited exactly once in the week; a unit-day never drives directly between two stops more than 260 apart.
\end{itemize}

Unit-days are interchangeable, so this is a capacitated vehicle-routing problem with at most 5U routes of at most Q stops.

\hypertarget{note-s2.-qubo-forms}{%
\section{Note S2. QUBO forms}\label{note-s2.-qubo-forms}}

Each QUBO has the form E(x) = f(x) + P g(x). Here f is the objective of the model and g a sum of penalties, all with integer coefficients. The value of g is never negative, and it is zero exactly for the vectors that describe a feasible solution with matching slack values. An integer between 0 and k is coded by \(\lfloor\log_2 k\rfloor\) + 1 binary variables, the last coefficient being reduced so that the largest value is k. With P = f(feasible) − f(min) + 1, where f(feasible) is the objective of any feasible solution and f(min) a lower bound of f over all bit vectors, every vector that breaks a constraint has a higher energy than that feasible solution, so every minimizer of E is an optimal solution of the model. Smaller weights can be enough in practice; choosing them is part of a device run. The Ising form follows from x = (1 + s) / 2 with s = ±1. Slack variables are written v.

\textbf{Rostering.}

\begin{itemize}
\tightlist
\item
  Demand: (\(\sum_{r}\) x(r,d,s) − n(d,s))².
\item
  Accredited reader or locum: (\(\sum\) over accredited readers of x(r,d,s) + u(d,s) − v − 1)², v between 0 and the smaller of n(d,s) and the number of accredited readers.
\item
  One session a day: x(r,d,1) x(r,d,2). Leave: x(r,d,s).
\item
  Six-day windows: (sessions in the window + v − 5)², v between 0 and 5.
\item
  Highest and lowest load: (sessions of r + v − H)² and (sessions of r − v′ − L)², with v, v′, H and L between 0 and 16.
\end{itemize}

\textbf{Location.} (\(\sum_{j}\) y(j) − p)²; (\(\sum_{j}\) x(i,j) − 1)²; x(i,j) (1 − y(j)). No slack is needed.

\textbf{Double reading.}

\begin{itemize}
\tightlist
\item
  Two readers: (\(\sum_{r}\) x(e,r) − 2)².
\item
  Accredited reader: (a − 1)(a − 2), where a is the number of accredited readers of the exam. This is zero for one or two and positive for none, without slack.
\item
  Workload: (\(\sum_{e}\) t(e) x(e,r) + v − T)², with v and T between 0 and C.
\end{itemize}

\textbf{Matched cohorts.} (\(\sum\) z(i,j) − target)²; one product z(i,j) z(k,l) for every two pairs that share a case or a control; for each site, (pairs of the site + v − cap)², with v between 0 and the cap.

\textbf{Routing.} The variable w(i,k,h) = 1 places stop i at position h of unit-day k, with h = 1, \ldots, Q.

\begin{itemize}
\tightlist
\item
  Every stop once: (\(\sum\) over k and h of w(i,k,h) − 1)².
\item
  One stop per position: 3 w(i,k,h) w(j,k,h) for every two stops. No empty position before a stop: \(\sum_{i}\) w(i,k,h+1) × (1 − \(\sum_{j}\) w(j,k,h)).
\item
  Forbidden legs: w(i,k,h) w(j,k,h+1) for stops more than 260 apart.
\item
  Objective: \(\sum\) d(0,i) w(i,k,1) + \(\sum\) d(i,0) w(i,k,h) + \(\sum\) (d(i,j) − d(i,0)) w(i,k,h) w(j,k,h+1). Every stop pays its way back to the depot, and this is replaced by the leg to the next stop where there is one.
\end{itemize}

The second product can be negative when a position holds two or more stops. The weight 3 compensates for it: with m(h) stops at position h, the two terms add up to 3/2 \(\sum\) m(h)(m(h) − 1) + \(\sum\) m(h+1)(1 − m(h)), which is at least 1 unless every position holds at most one stop and no gap precedes a stop. All occupancies of up to seven stops per position were checked for Q = 2, 3 and 4; beyond that the first sum dominates, because m(h) m(h+1) is at most half the sum of the two squares.

\needspace{14\baselineskip}

\textbf{Table S1. Variables of the QUBO forms.} Ranges are over the three seeds. The decision variables of rostering do not include the locum variables, which are counted with the slack variables and the coded loads.

{\footnotesize\setstretch{1.0}\setlength{\tabcolsep}{3.5pt}\begin{longtable}[]{@{}
  >{\raggedright\arraybackslash\hspace{0pt}}p{(\columnwidth - 8\tabcolsep) * \real{0.2883}}
  >{\raggedright\arraybackslash\hspace{0pt}}p{(\columnwidth - 8\tabcolsep) * \real{0.1821}}
  >{\raggedright\arraybackslash\hspace{0pt}}p{(\columnwidth - 8\tabcolsep) * \real{0.1832}}
  >{\raggedright\arraybackslash\hspace{0pt}}p{(\columnwidth - 8\tabcolsep) * \real{0.1631}}
  >{\raggedright\arraybackslash\hspace{0pt}}p{(\columnwidth - 8\tabcolsep) * \real{0.1832}}@{}}
\toprule\noalign{}
\begin{minipage}[b]{\linewidth}\raggedright\hspace{0pt}
Problem
\end{minipage} & \begin{minipage}[b]{\linewidth}\raggedright\hspace{0pt}
Scale
\end{minipage} & \begin{minipage}[b]{\linewidth}\raggedright\hspace{0pt}
Decision variables
\end{minipage} & \begin{minipage}[b]{\linewidth}\raggedright\hspace{0pt}
Slack and coded variables
\end{minipage} & \begin{minipage}[b]{\linewidth}\raggedright\hspace{0pt}
QUBO variables
\end{minipage} \\
\midrule\noalign{}
\endhead
\bottomrule\noalign{}
\endlastfoot
Radiologist rostering & single site & 448 & 738--742 & 1,186--1,190 \\
Radiologist rostering & cluster & 2,240 & 3,280--3,283 & 5,520--5,523 \\
Radiologist rostering & national & 3,864 & 5,524--5,529 & 9,388--9,393 \\
Radiologist rostering & beyond national & 16,800 & 23,203--23,206 & 40,003--40,006 \\
Screening-site location & single site & 5,055 & 0 & 5,055 \\
Screening-site location & cluster & 20,200 & 0 & 20,200 \\
Screening-site location & national & 75,600 & 0 & 75,600 \\
Screening-site location & beyond national & 201,500 & 0 & 201,500 \\
Double-reading assignment & single site & 120 & 32 & 152 \\
Double-reading assignment & cluster & 3,000 & 128 & 3,128 \\
Double-reading assignment & national & 55,200 & 560 & 55,760 \\
Double-reading assignment & beyond national & 800,000 & 1,809 & 801,809 \\
Matched-cohort selection & single site & 2,580--2,691 & 60 & 2,640--2,751 \\
Matched-cohort selection & cluster & 11,928--12,060 & 100 & 12,028--12,160 \\
Matched-cohort selection & national & 29,856--30,168 & 100 & 29,956--30,268 \\
Matched-cohort selection & beyond national & 118,896--121,308 & 140 & 119,036--121,448 \\
Mobile-unit routing & single site & 180 & 0 & 180 \\
Mobile-unit routing & cluster & 4,500 & 0 & 4,500 \\
Mobile-unit routing & national & 120,000 & 0 & 120,000 \\
Mobile-unit routing & beyond national & 480,000 & 0 & 480,000 \\
\end{longtable}}

\hypertarget{note-s3.-tests-of-the-qubo-forms}{%
\section{Note S3. Tests of the QUBO forms}\label{note-s3.-tests-of-the-qubo-forms}}

On small instances from the same generators, the QUBO was evaluated for every bit vector, and its minimum was compared with the optimum found by listing all solutions of the model:

\begin{itemize}
\tightlist
\item
  site location: 6 instances with 4 demand points, 4 sites and 2 open sites (20 QUBO variables);
\item
  double reading: 10 instances with 3 exams and 3 readers, with reading times of 1 to 4 minutes (up to 25 variables);
\item
  matched cohorts: 8 instances with 26 women and 2 sites (up to 18 variables);
\item
  routing: 4 instances with 4 stops, 2 unit-days and 3 positions (24 variables).
\end{itemize}

In every case the minimum of the QUBO was equal to the optimum of the model, and every minimizer met all constraints. A rostering QUBO has too many variables for this test even with 4 readers and 7 days (126 variables). There the model and the QUBO were both solved to proven optimality with CP-SAT on 2 instances, with equal optima; a third instance had no feasible roster at this size. The coefficients of the QUBO matrix were compared with f + P g on the same bit vectors.

\hypertarget{note-s4.-route-based-routing-model}{%
\section{Note S4. Route-based routing model}\label{note-s4.-route-based-routing-model}}

\textbf{Model.} Let R be the set of all feasible routes, that is all ordered sets of 1 to Q stops without a forbidden leg, and c(r) the length of route r from and to the depot. With z(r) = 1 if route r is used, minimize \(\sum\) c(r) z(r) such that every stop lies on exactly one used route and at most 5U routes are used.

\textbf{Lower bound.} The linear relaxation is solved by column generation. It starts from the single-stop routes and one artificial column per stop. In each round the dual prices \(\pi\)(i) of the stops and \(\mu\) ≤ 0 of the route limit are read, and up to 4,000 routes with a negative reduced cost c(r) − \(\sum\) \(\pi\)(i) − \(\mu\) are added. The search over routes is exact. For every pair of neighbouring middle stops, the best three partial routes on each side are combined; three are enough, because at most two of them can be excluded by a repeated stop. The procedure ends when no feasible route has a reduced cost below −0.000001. Distances are integers, so the value of the relaxation is rounded up.

\textbf{Plan and proof.} The integer programme over the generated routes is solved with HiGHS. A route can belong to a better plan only if its reduced cost does not exceed the difference between the best known objective and the relaxation. If at most one million such routes exist, they are listed and the integer programme over this list is solved to optimality.

\textbf{Certificate.} The bound can be checked without solving anything. If \(\sum\) \(\pi\)(i) + \(\mu\) ≤ c(r) holds for every feasible route r, summed over its stops, and \(\mu\) ≤ 0, then every plan z has a length of \(\sum\) c(r) z(r) ≥ \(\sum_{r}\) z(r) (\(\sum\) \(\pi\)(i) + \(\mu\)) ≥ \(\sum_{i}\) \(\pi\)(i) + 5U \(\mu\). The dual prices were rounded to six decimals and compared with the length of every feasible route in every order (Table S2). They will be released with the code. The optima of the single-site and cluster cells were also reproduced by a second solver (SCIP, as shipped with OR-Tools 9.10) on a complete list of routes generated by a separate program.

\needspace{26\baselineskip}

\textbf{Table S2. Route-based model, cell by cell.} The lower bound of the single-site and cluster cells is the proven optimum. The last two columns belong to the independent checks: the number of ordered routes compared with the dual prices, and the number of different sets of stops given to the second solver.

{\scriptsize\setstretch{1.0}\setlength{\tabcolsep}{2.6pt}\begin{longtable}[]{@{}
  >{\raggedright\arraybackslash\hspace{0pt}}p{(\columnwidth - 18\tabcolsep) * \real{0.1117}}
  >{\raggedright\arraybackslash\hspace{0pt}}p{(\columnwidth - 18\tabcolsep) * \real{0.1309}}
  >{\raggedright\arraybackslash\hspace{0pt}}p{(\columnwidth - 18\tabcolsep) * \real{0.0851}}
  >{\raggedright\arraybackslash\hspace{0pt}}p{(\columnwidth - 18\tabcolsep) * \real{0.1191}}
  >{\raggedright\arraybackslash\hspace{0pt}}p{(\columnwidth - 18\tabcolsep) * \real{0.0851}}
  >{\raggedright\arraybackslash\hspace{0pt}}p{(\columnwidth - 18\tabcolsep) * \real{0.0851}}
  >{\raggedright\arraybackslash\hspace{0pt}}p{(\columnwidth - 18\tabcolsep) * \real{0.0723}}
  >{\raggedright\arraybackslash\hspace{0pt}}p{(\columnwidth - 18\tabcolsep) * \real{0.0819}}
  >{\raggedright\arraybackslash\hspace{0pt}}p{(\columnwidth - 18\tabcolsep) * \real{0.1426}}
  >{\raggedright\arraybackslash\hspace{0pt}}p{(\columnwidth - 18\tabcolsep) * \real{0.0862}}@{}}
\toprule\noalign{}
\begin{minipage}[b]{\linewidth}\raggedright\hspace{0pt}
Scale /~seed
\end{minipage} & \begin{minipage}[b]{\linewidth}\raggedright\hspace{0pt}
Relaxation
\end{minipage} & \begin{minipage}[b]{\linewidth}\raggedright\hspace{0pt}
Rounds
\end{minipage} & \begin{minipage}[b]{\linewidth}\raggedright\hspace{0pt}
Routes generated
\end{minipage} & \begin{minipage}[b]{\linewidth}\raggedright\hspace{0pt}
Lower bound
\end{minipage} & \begin{minipage}[b]{\linewidth}\raggedright\hspace{0pt}
Plan of R3
\end{minipage} & \begin{minipage}[b]{\linewidth}\raggedright\hspace{0pt}
Unit-days used
\end{minipage} & \begin{minipage}[b]{\linewidth}\raggedright\hspace{0pt}
Time (s)
\end{minipage} & \begin{minipage}[b]{\linewidth}\raggedright\hspace{0pt}
Ordered routes checked
\end{minipage} & \begin{minipage}[b]{\linewidth}\raggedright\hspace{0pt}
Routes given to the second solver
\end{minipage} \\*
\midrule\noalign{}
\endhead
\bottomrule\noalign{}
\endlastfoot
single 0 & 2,672.33 & 2 & 74 & 2,899 & 2,899 & 5 of 5 & 0.1 & 218 & 79 \\*
single 1 & 2,572.00 & 2 & 99 & 2,572 & 2,572 & 4 of 5 & under 0.1 & 314 & 111 \\*
single 2 & 2,571.00 & 2 & 105 & 2,571 & 2,571 & 4 of 5 & under 0.1 & 386 & 123 \\*
cluster 0 & 10,379.00 & 3 & 3,838 & 10,428 & 10,428 & 20 of 25 & 0.4 & 45,220 & 12,556 \\*
cluster 1 & 10,868.33 & 4 & 3,375 & 11,064 & 11,064 & 20 of 25 & 0.6 & 33,462 & 9,539 \\*
cluster 2 & 10,404.58 & 3 & 3,841 & 10,537 & 10,537 & 20 of 25 & 0.5 & 42,406 & 11,491 \\*
national 0 & 37,685.30 & 12 & 23,406 & 37,686 & 38,049 & 75 of 100 & 109.4 & 638,895,600 & not run \\*
national 1 & 40,235.61 & 10 & 19,431 & 40,236 & 40,453 & 75 of 100 & 46.7 & 454,250,472 & not run \\*
national 2 & 37,908.20 & 11 & 21,426 & 37,909 & 38,138 & 75 of 100 & 109.5 & 643,671,106 & not run \\*
\end{longtable}}

\hypertarget{note-s5.-cells-beyond-national-scale}{%
\section{Note S5. Cells beyond national scale}\label{note-s5.-cells-beyond-national-scale}}

These cells do not enter the certification rule. CP-SAT proved optimality for rostering, for matched cohorts and for two of three double-reading seeds, with a gap of 0.33\% on the third (reproduction run). It left site location with gaps above 1\% in two runs, and the relaxed routing model returned no plan. On 26 December 2026, after the routing result of Section 3.8, both problems were given the standard method of their class, once, in one configuration, with the limit of 300 s.

\textbf{Routing.} The route-based model of Note S4 was run unchanged on 600 stops and 40 units, on two cores. The bound was available after 8 to 22 s and the plan at the time limit; the last step, the search for a proof of optimality, ended without a result.

\textbf{Site location.} These runs used the same machine. The assignment constraints are relaxed with multipliers u(i). For any multipliers, L(u) = \(\sum_{i}\) u(i) + the sum of the p smallest values \(\rho\)(j), with \(\rho\)(j) = \(\sum\) min(0, c(i,j) − u(i)) over the points that site j can serve, is a lower bound of the optimal cost. The multipliers are improved by subgradient steps. The sites that the relaxation opens are then improved by swapping one open site for a closed one as long as this lowers the cost. At the end the multipliers are rounded to integers and the bound is evaluated once more in integer arithmetic; the released multipliers let anyone repeat this evaluation. On the three national instances, where the optimum is known, the bound and the plan enclose it.

\needspace{19\baselineskip}

\textbf{Table S3. Results beyond national scale, and the three national location instances used as a test.} The last column gives the known optimum or the outcome of CP-SAT on the same instance (two runs for location). Every plan was priced again and every bound was checked by a separate program; for routing, all 10,210,731,390 / 8,022,438,948 / 9,215,627,834 feasible ordered routes were compared with the dual prices.

{\footnotesize\setstretch{1.0}\setlength{\tabcolsep}{3.5pt}\begin{longtable}[]{@{}
  >{\raggedright\arraybackslash\hspace{0pt}}p{(\columnwidth - 10\tabcolsep) * \real{0.3766}}
  >{\raggedright\arraybackslash\hspace{0pt}}p{(\columnwidth - 10\tabcolsep) * \real{0.1274}}
  >{\raggedright\arraybackslash\hspace{0pt}}p{(\columnwidth - 10\tabcolsep) * \real{0.1274}}
  >{\raggedright\arraybackslash\hspace{0pt}}p{(\columnwidth - 10\tabcolsep) * \real{0.0785}}
  >{\raggedright\arraybackslash\hspace{0pt}}p{(\columnwidth - 10\tabcolsep) * \real{0.0660}}
  >{\raggedright\arraybackslash\hspace{0pt}}p{(\columnwidth - 10\tabcolsep) * \real{0.2241}}@{}}
\toprule\noalign{}
\begin{minipage}[b]{\linewidth}\raggedright\hspace{0pt}
Instance
\end{minipage} & \begin{minipage}[b]{\linewidth}\raggedright\hspace{0pt}
Lower bound
\end{minipage} & \begin{minipage}[b]{\linewidth}\raggedright\hspace{0pt}
Best plan
\end{minipage} & \begin{minipage}[b]{\linewidth}\raggedright\hspace{0pt}
Gap
\end{minipage} & \begin{minipage}[b]{\linewidth}\raggedright\hspace{0pt}
Time (s)
\end{minipage} & \begin{minipage}[b]{\linewidth}\raggedright\hspace{0pt}
For comparison
\end{minipage} \\*
\midrule\noalign{}
\endhead
\bottomrule\noalign{}
\endlastfoot
Site location, national, seed 0 & 3,613,311 & 3,613,412 & 0.00\% & 1.1 & optimum 3,613,412 \\*
Site location, national, seed 1 & 3,598,802 & 3,601,234 & 0.07\% & 1.2 & optimum 3,601,173 \\*
Site location, national, seed 2 & 3,600,210 & 3,602,898 & 0.07\% & 1.2 & optimum 3,602,898 \\*
Site location, beyond national, seed 0 & 6,088,224 & 6,098,851 & 0.17\% & 7.4 & gaps 5.90\% and 5.10\% \\*
Site location, beyond national, seed 1 & 6,093,609 & 6,108,958 & 0.25\% & 7.8 & gaps 5.76\% and 5.29\% \\*
Site location, beyond national, seed 2 & 6,016,405 & 6,030,972 & 0.24\% & 7.7 & gaps 6.57\% and 4.89\% \\*
Routing, beyond national, seed 0 & 73,121 & 73,415 & 0.40\% & 300 & no plan found \\*
Routing, beyond national, seed 1 & 76,847 & 77,355 & 0.66\% & 302 & no plan found \\*
Routing, beyond national, seed 2 & 74,731 & 75,029 & 0.40\% & 300 & no plan found \\*
\end{longtable}}
\end{document}